\documentclass[pdflatex,sn-mathphys-num]{sn-jnl}
\usepackage[T1]{fontenc}
\usepackage{lmodern,microtype,amsmath,amssymb,mathtools,mathrsfs}
\usepackage{xcolor,tikz}

\let\orcidlogo\relax
\usepackage{orcidlink}
\usetikzlibrary{arrows.meta}
\definecolor{ochre}{HTML}{A55712}
\definecolor{plum}{HTML}{744B81}
\definecolor{ink}{HTML}{163F5A}
\definecolor{teal}{HTML}{00685F}
\hypersetup{
  pdfauthor={Qing-Jie Yuan, Le-Feng Chen, Bitao Wang, Kilar Zhang},
  pdftitle={Rank reduction of generalized Jack and Macdonald polynomials and the AGT correspondence}
}
\theoremstyle{thmstyleone}
\newtheorem{theorem}{Theorem}[section]
\newtheorem{cor}[theorem]{Corollary}
\newtheorem{lemma}[theorem]{Lemma}
\newtheorem{prop}[theorem]{Proposition}
\numberwithin{equation}{section}
\allowdisplaybreaks[2]
\newcommand{\CT}{\operatorname{CT}}

\begin{document}

\title[Rank reduction and the AGT correspondence]{Rank reduction of generalized Jack and Macdonald polynomials and the AGT correspondence}

\author[1]{\fnm{Qing-Jie} \sur{Yuan}\,\orcidlink{0009-0003-5281-4671}}
\author[2]{\fnm{Le-Feng} \sur{Chen}\,\orcidlink{0009-0008-4363-3162}}
\author*[2]{\fnm{Bitao} \sur{Wang}}\email{bitao.wang@hnu.edu.cn}
\author*[3,4,5]{\fnm{Kilar} \sur{Zhang}\,\orcidlink{0000-0001-6776-9074}}\email{kilar@shu.edu.cn}

\affil[1]{\orgdiv{Department of Physics and Astronomy}, \orgname{Uppsala University}, \orgaddress{\street{Box 516}, \postcode{SE-75120} \city{Uppsala}, \country{Sweden}}}
\affil[2]{\orgdiv{School of Physics and Electronics}, \orgname{Hunan University}, \orgaddress{\city{Changsha} \postcode{410082}, \country{China}}}
\affil[3]{\orgdiv{Department of Physics and Institute for Quantum Science and Technology}, \orgname{Shanghai University}, \orgaddress{\city{Shanghai} \postcode{200444}, \country{China}}}
\affil[4]{\orgname{Shanghai Key Lab for Astrophysics}, \orgaddress{\city{Shanghai} \postcode{200234}, \country{China}}}
\affil[5]{\orgname{Shanghai Key Laboratory of High Temperature Superconductors}, \orgaddress{\city{Shanghai} \postcode{200444}, \country{China}}}

\abstract{\unboldmath We prove a rank reduction theorem for the generalized Jack and Macdonald polynomials. At suitably tuned spectral parameters, integrating one layer of screening charges over circles reduces a generalized polynomial in $N$ colours to a multiple of a single polynomial in $N-1$ colours. Each box contributes one matter factor to the coefficient. Iterating the theorem gives closed product formulas for the screening averages. Pairing two such averages in the Dotsenko--Fateev integral reproduces the instanton partition function of $U(N)$ gauge theory with $2N$ flavours term by term. This proves the four-point AGT relation of four and five dimensions in a generic $\Omega$-background. Physically, each reduction is a Higgsing at an instanton fixed point: a fundamental field breaks $U(N)$ to $U(N-1)$, and its missing modes produce the matter factors. Deforming the circles onto the real line turns the circular integrals into real $A_{N-1}$ Selberg integrals, which proves the factorization proposed by Mironov, Morozov and Zenkevich; in five dimensions, taking residues gives Jackson sums.}


\maketitle

\section{Introduction}
The AGT correspondence identifies conformal blocks of Liouville and Toda theories with instanton partition functions \cite{Nekrasov:2003,Nekrasov:2006} of four-dimensional $\mathcal N=2$ gauge theories \cite{Alday:2010,Wyllard:2009}, and its five-dimensional version relates the blocks of the $q$-deformed Virasoro and $\mathcal W$ algebras to instanton sums on a circle \cite{Awata:2010a,Awata:2010b}. In four dimensions, a basis was constructed in tensor products of Virasoro and Heisenberg highest-weight modules in which the matrix elements of primary fields reproduce the bifundamental factors \cite{Alba:2011}. Its states are represented by generalized Jack polynomials, and the construction was extended to the $\mathcal W_N$ algebras \cite{Fateev:2012}. In five dimensions generalized Macdonald polynomials play the same role \cite{Awata:2011}. The corresponding vertex operator is built from the trivalent intertwiners introduced in \cite{Awata:2012}. Fukuda, Ohkubo and Shiraishi proved that its matrix elements factorize in this basis, yielding the five-dimensional AGT relation for $U(N)$ with $2N$ flavours \cite{Fukuda:2020}. At special spectral parameters, certain generalized Macdonald polynomials are proportional to singular vectors constructed from screening currents \cite{Ohkubo:2019}. Geometric approaches to the AGT correspondence were developed in \cite{Schiffmann:2013,Maulik:2019}, and in the $q$-deformed case by Negu\textcommabelow{t} \cite{Negut:2018}.
\par
A Toda block can also be written as a Dotsenko--Fateev integral over screening charges \cite{Dotsenko:1984,Dijkgraaf:2009,Mironov:2010,Mironov:2011a}, with a $q$-deformed counterpart in five dimensions \cite{Awata:2010b,Mironov:2012,Aganagic:2014}. Expanding the interaction between the two groups of screening charges reduces the AGT relation to Selberg averages of generalized polynomials. Morozov and Smirnov \cite{Morozov:2014} conjectured that each two-colour average factorizes into the matter contribution of a single fixed point. Mironov, Morozov and Zenkevich (MMZ) \cite{Mironov:2014} extended the conjecture to higher rank, and Zenkevich conjectured the five-dimensional analogue for two colours \cite{Zenkevich:2015}. At $\beta=1$ the generalized polynomials reduce to products of Schur polynomials, and this route proves the relation for $SU(2)$ in four and five dimensions \cite{Mironov:2011b,Mironov:2012}. For higher rank, the Selberg integral conjectured in \cite{Zhang:2011} was evaluated in \cite{Albion:2021}, and these results led to proofs of the higher-rank relation at $\beta=1$ in four and five dimensions \cite{Yuan:2024,Shen:2024}. At generic $\beta$, the four-dimensional two-colour factorization was proved in \cite{Chen:2026}. The higher-rank MMZ conjecture was open.
\par
We replace the real integrations by integrations over circles. At suitably tuned spectral parameters, integrating one layer merges the first two Young diagrams and reduces a generalized Jack or Macdonald polynomial in $N$ colours to a single generalized polynomial in $N-1$ colours. Each box contributes one matter factor to the coefficient (Theorem~\ref{th:drop}). For ordinary Jack and Macdonald polynomials, the corresponding integral transformation adds a rectangle to the Young diagram \cite{Awata:1995,Awata:1996}.
\par
The reduction has a physical interpretation as Higgsing at an instanton fixed point. With the same tuning, a fundamental Higgs field breaks $U(N)$ to $U(N-1)$ and induces precisely the merger of Young diagrams found in the integral. Its missing modes account for the matter factors.
\par
Iteration leaves an ordinary Jack or Macdonald polynomial whose evaluation gives a product formula for the screening average. Pairing two averages in the Dotsenko--Fateev integral reproduces the instanton sum term by term, proving four-point AGT in four and five dimensions. We recover Selberg integrals by contour deformation and Jackson sums by residues. Continuing in the exponents proves the MMZ factorization for arbitrary $N$ and generic $\beta$ and its five-dimensional analogue. A companion Letter \cite{Chen:2026b} derives the same product formula by an independent method, from a Ward identity for the summand of the Jackson sum.

\section{Rank reduction under circular integration}\label{sec:drop}
\subsection{Generalized Jack and Macdonald polynomials}\label{sec:bases}
A partition $Y$ has row lengths $Y_i$ and column lengths $Y'_j$. We write $(i,j)\in Y$ for $1\le i\le\ell(Y)$ and $1\le j\le Y_i$, and $|Y|=\sum_{i=1}^{\ell(Y)}Y_i$. A tuple $\mathbf Y=(Y^1,\ldots,Y^N)$ consists of one partition per colour, with $|\mathbf Y|=\sum_{c=1}^N|Y^c|$.
\par
Write $\mathbf p=(p^1,\ldots,p^N)$ for the independent families of power sums $p^c=(p^c_k)_{k\ge1}$, with $\deg p^c_k=k$. For $X=(x_1,\ldots,x_m)$ write $p(X)=(p_k(X))_{k\ge1}$ with $p_k(X)=\sum_{I=1}^m x_I^k$. The $P_Y$ are monic Jack polynomials with parameter $1/\beta$ or monic Macdonald polynomials with parameters $q,t$. We use $P_Y(X)$ for variables $X$ and $P_Y[p]$ for prescribed power sums $p$, such as $p^c$ or $p(X)-p(Z)$.
\par
The spectral parameter of colour $c$ is $a_c$ in the Jack case and $A_c\ne0$ in the Macdonald case. Write $\mathbf a=(a_1,\ldots,a_N)$ and $\mathbf A=(A_1,\ldots,A_N)$. For the box $(i,j)\in Y^c$, define
\[
 \chi^c_{i,j}=a_c+j-1-\beta(i-1),\qquad
 \Xi^c_{i,j}=A_c q^{j-1}t^{1-i}.
\]
Put $\varepsilon=1-\beta$, $\tau=t/q$ and $\kappa=(1-q)(1-t^{-1})$, and write $\mathsf K_Y=\sum_{(i,j)\in Y}q^{j-1}t^{1-i}$ and $\mathsf K_{\mathbf Y}=\sum_{c=1}^N A_c\mathsf K_{Y^c}=\sum_{c=1}^N\sum_{(i,j)\in Y^c}\Xi^c_{i,j}$. We take parameters to be generic subject to the stated constraints and extend rational identities to all regular specializations.
\par
For Jack polynomials on one alphabet, write $\partial_k=\partial_{p_k}$, $D=\sum_{k>0}k p_k\partial_k$ and
\begin{equation}\label{eq:cut}
 \mathscr D=\tfrac12\sum_{k,l>0}
 \left(klp_{k+l}\partial_k\partial_l+
       \beta(k+l)p_kp_l\partial_{k+l}\right)
       +\tfrac{\varepsilon}2\sum_{l>0}l(l-1)p_l\partial_l .
\end{equation}
On $N$ colours let $\mathscr D_c$ and $D_c$ act on $p^c$ and set
\begin{equation}\label{eq:gen}
 \mathcal H_{\mathbf a}=\sum_{c=1}^N(\mathscr D_c+a_cD_c)
       +\varepsilon\sum_{1\le c<b\le N}\sum_{l>0} l^2p^c_{l}\partial_{p^b_{l}} .
\end{equation}
This is the Hamiltonian $\mathcal H_\beta$ of \cite{Ohkubo:2017} with $u'_c=a_c-\varepsilon/2$. The first sum in \eqref{eq:gen} acts diagonally on the products $B_{\mathbf Y}=\prod_{c=1}^N P_{Y^c}[p^c]$ of ordinary Jack polynomials, with eigenvalues \cite{Macdonald:1995}, \cite{Stanley:1989}
\[
 \mathcal E_{\mathbf Y}=\sum_{c=1}^N\sum_{(i,j)\in Y^c}\chi^c_{i,j}.
\]
In the second sum, $p^c_l\partial_{p^b_l}$ transfers degree $l$ from colour $b$ to colour $c<b$.
\par
For Macdonald polynomials let $\CT_w$ denote the constant term in $w$, with the exponential expanded in nonnegative powers of $w$. Set
\begin{equation}\label{H}
 \begin{aligned}
 H_{\mathbf A} f&=\sum_{c=1}^N A_c\CT_w
 \exp\left(\sum_{k>0}\frac{1-t^{-k}}{k}w^k
 \left[p^c_{k}+(1-\tau^k)\sum_{b=1}^{c-1}p^b_{k}\right]\right)\\
 &\hspace{30mm}{}\times f\big(p^b_{k}+\delta_{bc}(q^k-1)w^{-k}\big).
 \end{aligned}
\end{equation}
This is the zero mode of the current in \cite{Bourgine:2025} with $n_\alpha=0$, $u_\alpha=A_\alpha$ and $(q_1,q_2,q_3)=(t^{-1},q,\tau)$. Keeping only $p^c_k$ in the square brackets of \eqref{H} leaves one operator per colour. Their sum acts diagonally on the Macdonald products $B^\times_{\mathbf Y}=\prod_{c=1}^N P_{Y^c}[p^c]$, with eigenvalues \cite{Macdonald:1995}
\[
 \mathcal E^\times_{\mathbf Y}=\sum_{c=1}^N A_c-\kappa\mathsf K_{\mathbf Y}.
\]
In the $c$th summand a monomial of degree $d$ in the exponential carries $w^d$. To contribute to the constant term, the shift must remove degree $d$ from colour $c$. Each factor $p^b_k$ with $b<c$ thus transfers degree $k$ from $c$ to $b$.
\par
To track these transfers at fixed total degree, put
\[
 s_j(\mathbf Y)=\sum_{c=1}^j |Y^c|,\qquad
 \mathbf s(\mathbf Y)=(s_1(\mathbf Y),\ldots,s_{N-1}(\mathbf Y)).
\]
A transfer of degree $l$ from colour $b$ to colour $c<b$ increases $s_j$ by $l$ for $c\le j<b$ and leaves the other sums unchanged. Write $\mathbf s(\mathbf W)>\mathbf s(\mathbf Y)$ if $s_j(\mathbf W)\ge s_j(\mathbf Y)$ for all $j$ with at least one strict inequality.
\par
The monic generalized Jack polynomial $\mathcal J_{\mathbf Y}(\mathbf p;\mathbf a)$ \cite{Ohkubo:2017} and the monic generalized Macdonald polynomial $\mathcal P_{\mathbf Y}(\mathbf p;\mathbf A)$ \cite{Ohkubo:2017,Bourgine:2025} are the unique solutions of
\begin{align}
 \mathcal J_{\mathbf Y}&=B_{\mathbf Y}+\sum_{\mathbf s(\mathbf W)>\mathbf s(\mathbf Y)}r_{\mathbf Y,\mathbf W} B_{\mathbf W},
 &\mathcal H_{\mathbf a} \mathcal J_{\mathbf Y}&=\mathcal E_{\mathbf Y} \mathcal J_{\mathbf Y},\label{eq:monic}\\
 \mathcal P_{\mathbf Y}&=B_{\mathbf Y}^\times+\sum_{\mathbf s(\mathbf W)>\mathbf s(\mathbf Y)}r^\times_{\mathbf Y,\mathbf W} B_{\mathbf W}^\times,
 &H_{\mathbf A}\mathcal P_{\mathbf Y}&=\mathcal E^\times_{\mathbf Y}\mathcal P_{\mathbf Y}.\label{eq:monicM}
\end{align}
Each correction changes a colour degree $|Y^c|$. This changes the coefficient of $a_c$ in the Jack energy or the number of monomials multiplying $A_c$ in the Macdonald content sum, so the triangular equations determine every coefficient.
\par
To simplify the statement of Theorem~\ref{th:drop}, we use a second normalization. Put $n(Y)=\sum_{i=1}^{\ell(Y)}(i-1)Y_i$. The arm and leg relative to $Y$ are $A_Y(i,j)=Y_i-j$ and $L_Y(i,j)=Y'_j-i$, also when $(i,j)$ belongs to another diagram. We use the hook products
\[
 h_Y=\prod_{(i,j)\in Y}\big(A_Y(i,j)+\beta(L_Y(i,j)+1)\big),\qquad
 c_Y=\prod_{(i,j)\in Y}\big(1-q^{A_Y(i,j)}t^{L_Y(i,j)+1}\big)
\]
and the Nekrasov factors
\begin{align}
 \mathsf N_{Y,W}(x)&=
 \prod_{(i,j)\in Y}\big(x-A_W(i,j)-\beta(L_Y(i,j)+1)\big)\notag\\
 &\quad{}\times\prod_{(i,j)\in W}\big(x+A_Y(i,j)+1+\beta L_W(i,j)\big),
 \label{eq:nekdef}\\
 N_{Y,W}(z)&=
 \prod_{(i,j)\in Y}\big(1-zq^{-A_W(i,j)}t^{-L_Y(i,j)-1}\big)\notag\\
 &\quad{}\times\prod_{(i,j)\in W}\big(1-zq^{A_Y(i,j)+1}t^{L_W(i,j)}\big).
 \label{nek0}
\end{align}
The normalization coefficients are
\begin{equation}\label{eq:C}
 C_{\mathbf Y}(\mathbf a)=\prod_{c=1}^N h_{Y^c}
       \prod_{1\le c<b\le N}\left[(-1)^{|Y^b|}\mathsf N_{Y^c,Y^b}(a_c-a_b)\right],
\end{equation}
\begin{equation}\label{eq:CM}
 C^\times_{\mathbf Y}(\mathbf A)=\prod_{c=1}^N c_{Y^c}
       \prod_{1\le c<b\le N}\left[N_{Y^c,Y^b}(A_c/A_b)
       \prod_{(i,j)\in Y^b}(-\Xi^b_{i,j}/A_c)\right].
\end{equation}
We define the generalized Jack and Macdonald polynomials by
\begin{equation}\label{eq:Jforms}
 J_{\mathbf Y}(\mathbf p;\mathbf a)=C_{\mathbf Y}(\mathbf a)\,\mathcal J_{\mathbf Y}(\mathbf p;\mathbf a),\qquad
 J^\times_{\mathbf Y}(\mathbf p;\mathbf A)=
 \frac{C^\times_{\mathbf Y}(\mathbf A)}{\prod_{c=1}^N t^{n(Y^c)}}\,\mathcal P_{\mathbf Y}(\mathbf p;\mathbf A).
\end{equation}

\subsection{The circular integral}\label{sec:integral}
\begin{samepage}
Fix nonnegative integers $m,L$. Let $Z=(z_1,\ldots,z_m)$ be the positions of the screening charges in one layer and $X=(x_1,\ldots,x_{m'})$ those in the next, which are held fixed. Let $f$ be a polynomial in $Z,p(X),p^3,\ldots,p^N$, symmetric in $Z$. We integrate each $z_i$ counterclockwise on $|z_i|=R$. In the products, $z_i,z_j$ range over $Z$ and $x_j$ over $X$. For $\beta>0$ and $|x_j|<R$ for all $j$, set
\begin{equation}\label{eq:edge}
 \mathcal I_{m,L}^{(\beta)}[f](X)
 =\oint f\prod_{i<j}|1-z_i/z_j|^{2\beta}
 \prod_{i,j}(1-x_j/z_i)^{-\beta}
 \prod_{i}z_i^L\frac{dz_i}{2\pi\mathrm i z_i}.
\end{equation}
We take the branch of $(1-x_j/z_i)^{-\beta}$ equal to one at $x_j/z_i=0$. For $0<q,t<1$ and $|x_j|<qR$ for all $j$, put $(z;q)_l=\prod_{j=0}^{l-1}(1-zq^j)$ (allowing $l=\infty$) and set
\begin{equation}\label{eq:medge}
 \mathcal I_{m,L}^{(q,t)}[f](X)
 =\oint f\prod_{i\ne j}\frac{(z_i/z_j;q)_\infty}{(tz_i/z_j;q)_\infty}
 \prod_{i,j}\frac{(tx_j/z_i;q)_\infty}{(x_j/z_i;q)_\infty}
 \prod_{i}z_i^L\frac{dz_i}{2\pi\mathrm i z_i}.
\end{equation}
\end{samepage}
\par
For $N\ge2$ we insert a polynomial in $\mathbf p$ into \eqref{eq:edge} or \eqref{eq:medge} by setting
\begin{equation}\label{eq:localsub}
 (p^1,p^2)=
 \begin{cases}
 (p(Z),p(X)-p(Z))&\text{for Jack},\\
 (p(\sigma Z),p(\sigma'X)-p(\sigma Z))&\text{for Macdonald},
 \end{cases}
\end{equation}
where $\sigma\ne0$, $\sigma'=\tau\sigma$ and $p_k(\sigma Z)=\sigma^k p_k(Z)$. In both cases $p^1+p^2$ is independent of $Z$ and $p^3,\ldots,p^N$ remain unchanged. Expanding in $x_j/z_i$, only finitely many terms survive the integration. The result is a polynomial in $p(X)$ whose coefficients do not depend on $m'$, so we treat $p(X)$ as independent variables.

\subsection{Merging two colours}\label{sec:statement}
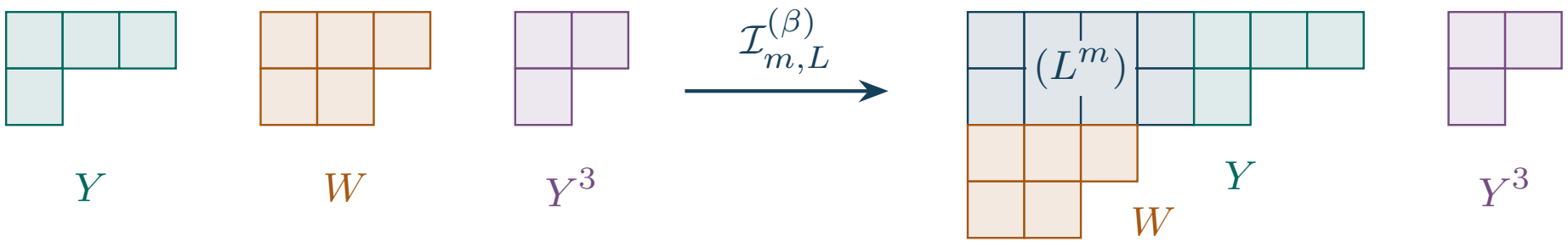
\begin{figure}[htbp]
\centering
\begin{tikzpicture}[x=4.4mm,y=-4.4mm,font=\small,>=Stealth]
\def\yd#1#2#3#4{\begin{scope}[shift={(#1,#2)}]
  \foreach \len [count=\row from 0] in {#3}{
   \foreach \col in {1,...,\len}{
    \draw[draw=#4,fill=#4!13,line width=.45pt]
      (\col-1,\row) rectangle (\col,\row+1);}}
  \end{scope}}
\yd{0}{0}{3,1}{teal}
\yd{4.5}{0}{3,2}{ochre}
\yd{9}{0}{2,1}{plum}
\node[teal] at (1.5,3.1) {$Y$};
\node[ochre] at (6,3.1) {$W$};
\node[plum] at (10,3.1) {$Y^3$};
\draw[->,ink,thick] (12,1.4) -- node[above] {$\mathcal I_{m,L}^{(\beta)}$} (15.6,1.4);
\yd{17}{0}{4,4}{ink}
\yd{21}{0}{3,1}{teal}
\yd{17}{2}{3,2}{ochre}
\yd{25.5}{0}{2,1}{plum}
\node[ink,fill=ink!13,inner sep=1.5pt] at (19,1) {$(L^m)$};
\node[teal,anchor=west] at (21.25,2.9) {$Y$};
\node[ochre,anchor=west] at (19.6,3.7) {$W$};
\node[plum] at (26.5,3.1) {$Y^3$};
\end{tikzpicture}
\caption{One integration reduces three colours to two. For $m=2$ and $L=4$, the diagrams $Y=(3,1)$ and $W=(3,2)$ merge into $(7,5,3,2)$. The third diagram $Y^3=(2,1)$ contributes three factors to the coefficient.}\label{fig:merge}
\end{figure}

Write $\mathbf Y=(Y,W,Y^3,\ldots,Y^N)$ with $\ell(Y)\le m$ and $W_1\le L$. Attach $Y$ to the right of the rectangle $(L^m)$ and $W$ below it, as in Figure~\ref{fig:merge}. Thus
\begin{equation}\label{eq:merge}
 \begin{aligned}
 \widetilde Y&=(L+Y_1,\ldots,L+Y_m,W_1,W_2,\ldots),\\
 \widetilde{\mathbf Y}&=(\widetilde Y,Y^3,\ldots,Y^N),\qquad
 \mathbf R=((L^m),\varnothing,\ldots,\varnothing).
 \end{aligned}
\end{equation}

To preserve the contents of the shifted boxes, we choose the reduced spectra and the masses $\mu,M$ by
\begin{equation}\label{eq:tuning}
 \begin{gathered}
 \mathbf a'=(a',a_3,\ldots,a_N),\qquad \mathbf A'=(A',A_3,\ldots,A_N),\\
 \begin{aligned}
 a_1&=a'+L,& a_2&=a'-\beta m,& \mu&=a_1-\beta m=a_2+L,\\
 A_1&=A'q^L,& A_2&=A't^{-m},& M&=A_1t^{-m}=A_2q^L.
 \end{aligned}
 \end{gathered}
\end{equation}
Let $\chi(\mathbf Y)$ and $\Xi(\mathbf Y)$ denote the multisets of contents at $\mathbf a$ and $\mathbf A$, respectively. For $\widetilde{\mathbf Y}$ and $\mathbf R$ use $\mathbf a'$ and $\mathbf A'$. Then
\begin{equation}\label{eq:multiset}
 \chi(\widetilde{\mathbf Y})=\chi(\mathbf R)\sqcup\chi(\mathbf Y),\qquad
 \Xi(\widetilde{\mathbf Y})=\Xi(\mathbf R)\sqcup\Xi(\mathbf Y).
\end{equation}
\par
By Section~\ref{sec:ordinary} both integrals send $1$ to a multiple of $P_{(L^m)}(X)$. We define the constants $c_{m,L}$ by
\begin{equation}\label{eq:vac}
\begin{aligned}
 \mathcal I_{m,L}^{(\beta)}[1](X)
 &=c_{m,L}^{(\beta)}(\mathbf a')\,C_{\mathbf R}(\mathbf a')P_{(L^m)}(X),\\
 \mathcal I_{m,L}^{(q,t)}[1](X)
 &=c_{m,L}^{(q,t)}(\mathbf A')\,C^\times_{\mathbf R}(\mathbf A')t^{-n((L^m))}P_{(L^m)}(X).
\end{aligned}
\end{equation}
\par
\begin{samepage}
\begin{theorem}[One-step rank reduction]\label{th:drop}
Let $m,L$ be nonnegative integers with $\ell(Y)\le m$ and $W_1\le L$. Use the substitution \eqref{eq:localsub} and the spectra \eqref{eq:tuning}. Take generic $\beta>0$ for Jack or generic $0<q,t<1$ for Macdonald, with generic spectral parameters for colours $3,\ldots,N$. The following identities hold as polynomials in $p(X),p^3,\ldots,p^N$.
\begin{align}
 &\begin{aligned}
 &\mathcal I_{m,L}^{(\beta)}\big[J_{\mathbf Y}(p(Z),p(X)-p(Z),p^3,\ldots,p^N;\mathbf a)\big](X)\\
 &\quad=c_{m,L}^{(\beta)}(\mathbf a')\left[\prod_{c=1}^N\prod_{(i,j)\in Y^c}(\chi^c_{i,j}-\mu)\right]
 J_{\widetilde{\mathbf Y}}(p(X),p^3,\ldots,p^N;\mathbf a'),
 \end{aligned}\label{eq:drop4}\\[3pt]
 &\begin{aligned}
 &\mathcal I_{m,L}^{(q,t)}\big[J^\times_{\mathbf Y}(p(\sigma Z),p(\sigma'X)-p(\sigma Z),p^3,\ldots,p^N;\mathbf A)\big](X)\\
 &\quad=\frac{c_{m,L}^{(q,t)}(\mathbf A')}{(\sigma')^{mL}\tau^{|Y|}}\left[\prod_{c=1}^N\prod_{(i,j)\in Y^c}(1-\Xi^c_{i,j}/M)\right]
 J^\times_{\widetilde{\mathbf Y}}(p(\sigma'X),p^3,\ldots,p^N;\mathbf A').
 \end{aligned}\label{eq:drop5}
\end{align}
For fixed $m,L$ the identities extend to every point of \eqref{eq:tuning} where both sides are regular.
\end{theorem}
\end{samepage}
\par
In \eqref{eq:drop5} the factor $(\sigma')^{-mL}$ cancels the scaling of the rectangle by $\sigma'$, and each box of $Y$ contributes $\sigma/\sigma'=\tau^{-1}$ as its scale changes from $\sigma$ to $\sigma'$.

\section{Iterating the reduction}\label{sec:chain}
After $N-1$ reductions we can evaluate the remaining ordinary polynomial explicitly.
\par
Take integers $n_c\ge0$ for $1\le c\le N$ and $L_r>0$ for $1\le r<N$. Set
\[
 K_0=0,\qquad K_c=\sum_{b=1}^c n_b,\qquad
 \mathbf K=(K_1,\ldots,K_N),\qquad \mathbf L=(L_1,\ldots,L_{N-1}).
\]
Set $X_0=\varnothing$, $X_c=(x_{c,1},\ldots,x_{c,K_c})$ and $|x_{N,i}|\le R_N=1$. Integrate each $x_{r,i}$ for $r<N$ counterclockwise on $|x_{r,i}|=R_r$, with $R_{r+1}<R_r$ for Jack and $R_{r+1}<qR_r$ for Macdonald.
\par
For $f=f(X_1,\ldots,X_N)$ the two integrals are
\[
 \mathcal I_{\mathbf K,\mathbf L}^{(\beta)}[f](X_N)
 =\oint f\prod_{r=1}^{N-1}\Big[\prod_{i<j}|1-x_{r,i}/x_{r,j}|^{2\beta}
   \prod_{i,j}(1-x_{r+1,j}/x_{r,i})^{-\beta}
   \prod_{i}x_{r,i}^{L_r}\frac{dx_{r,i}}{2\pi\mathrm i x_{r,i}}\Big],
\]
\[
 \mathcal I_{\mathbf K,\mathbf L}^{(q,t)}[f](X_N)
 =\oint f\prod_{r=1}^{N-1}\Big[\prod_{i\ne j}\frac{(x_{r,i}/x_{r,j};q)_\infty}{(tx_{r,i}/x_{r,j};q)_\infty}
   \prod_{i,j}\frac{(tx_{r+1,j}/x_{r,i};q)_\infty}{(x_{r+1,j}/x_{r,i};q)_\infty}
   \prod_{i}x_{r,i}^{L_r}\frac{dx_{r,i}}{2\pi\mathrm i x_{r,i}}\Big].
\]
Here $x_{r,i},x_{r,j}$ run over $X_r$ and $x_{r+1,j}$ over $X_{r+1}$.
\par
To satisfy \eqref{eq:tuning} at every step, we relate the spectra $\mathbf a,\mathbf A$ and masses $\boldsymbol\mu=(\mu_1,\ldots,\mu_N)$, $\mathbf M=(M_1,\ldots,M_N)$ by
\begin{equation}\label{eq:chainparams}
 \begin{aligned}
 a_c-\mu_c&=\beta n_c, & \mu_r-a_{r+1}&=L_r,\\
 A_c/M_c&=t^{n_c}, & M_r/A_{r+1}&=q^{L_r}.
 \end{aligned}
\end{equation}
For the Macdonald integral put
\begin{equation}\label{eq:scales}
 \mathfrak b=\frac{\prod_{c=1}^N A_c}{\prod_{f=1}^N M_f},\qquad
 \sigma_c=\frac{t}{\mathfrak b}\tau^{c-N}.
\end{equation}
Thus $\mathfrak b=t^{K_N}$ on \eqref{eq:chainparams}. In the integrand we replace each $p^c_k$ by
\begin{equation}\label{sub}
 \mathsf p^c_k=
 \begin{cases}
 \displaystyle\sum_{i=1}^{K_c}x_{c,i}^k-\sum_{i=1}^{K_{c-1}}x_{c-1,i}^k &\text{for Jack},\\[6pt]
 \displaystyle\sigma_c^k\sum_{i=1}^{K_c}x_{c,i}^k-\sigma_{c-1}^k\sum_{i=1}^{K_{c-1}}x_{c-1,i}^k &\text{for Macdonald},
 \end{cases}
\end{equation}
omitting the second term for $c=1$. With $\mathsf T_j=(t^{j-i})_{i=1}^j$, the normalized averages are
\[
 \begin{aligned}
 \left\langle f(\mathbf p)\right\rangle_{\mathbf a,\boldsymbol\mu}^{(\beta)}
 &=\frac{\mathcal I_{\mathbf K,\mathbf L}^{(\beta)}[f(\mathsf p)](1^{K_N})}
        {\mathcal I_{\mathbf K,\mathbf L}^{(\beta)}[1](1^{K_N})},\qquad
 \left\langle f(\mathbf p)\right\rangle_{\mathbf A,\mathbf M}^{(q,t)}
 =\frac{\mathcal I_{\mathbf K,\mathbf L}^{(q,t)}[f(\mathsf p)](\mathsf T_{K_N})}
        {\mathcal I_{\mathbf K,\mathbf L}^{(q,t)}[1](\mathsf T_{K_N})}.
 \end{aligned}
\]
\begin{samepage}
\begin{cor}\label{th:product}
Let $|\mathbf Y|\le d_{\max}$ and $L_r\ge d_{\max}$ for every $r$. For the parameters \eqref{eq:chainparams} and scales $\sigma_c$ of \eqref{eq:scales}, the normalized averages are
\begin{equation}\label{eq:box}
 \left\langle J_{\mathbf Y}(\mathbf p;\mathbf a)\right\rangle_{\mathbf a,\boldsymbol\mu}^{(\beta)}=
 \prod_{c,f=1}^N\prod_{(i,j)\in Y^c}(\chi^c_{i,j}-\mu_f),
\end{equation}
\begin{equation}\label{eq:mbox}
 \left\langle J^\times_{\mathbf Y}(\mathbf p;\mathbf A)\right\rangle_{\mathbf A,\mathbf M}^{(q,t)}=
 \prod_{c=1}^N\sigma_c^{|Y^c|}\prod_{c,f=1}^N\prod_{(i,j)\in Y^c}\left(1-\frac{\Xi^c_{i,j}}{M_f}\right).
\end{equation}
For any polynomial insertion these formulas give the unique rational continuation of the normalized average in the spectra, masses and deformation parameters.
\end{cor}
\end{samepage}
\begin{proof}
Appendix~\ref{app:regular} gives regularity of the triangular recursions for generic deformation parameters, and $Y^{r+1}_1\le d_{\max}\le L_r$ at each step. Suppose first that $\ell(Y^c)\le n_c$ for all $c$. Apply Theorem~\ref{th:drop} to the numerator and denominator, leaving the later power sums free.
\par
Suppose that before step $r$ in each integral the first $r$ colours have merged into one diagram with at most $K_r$ rows and the later diagrams are unchanged. We integrate $Z=X_r$ with $X=X_{r+1}$ fixed, taking $(m,L)=(K_r,L_r)$. The first colour has parameter $\mu_r+\beta K_r$ or $M_rt^{K_r}$ and power sums $p(X_r)$ or $p(\sigma_r X_r)$. This holds at $r=1$ since $K_1=n_1$. To pass to $r+1$, merge with $Y^{r+1}$ in the numerator and with $\varnothing$ in the denominator. By \eqref{eq:chainparams} the mass in \eqref{eq:tuning} is $\mu_r$ or $M_r$, and \eqref{sub} gives \eqref{eq:localsub} since $\sigma_{r+1}=\tau\sigma_r$. The merged diagram has at most $K_{r+1}$ rows by \eqref{eq:merge}. Its parameter is $a_{r+1}+\beta K_r=\mu_{r+1}+\beta K_{r+1}$ or $A_{r+1}t^{K_r}=M_{r+1}t^{K_{r+1}}$.
\par
Each merger adds the contents of the same rectangle to both tuples by \eqref{eq:multiset}. The extra contents in the numerator are therefore exactly those of $\mathbf Y$. At step $r$ each box $(i,j)$ from an earlier rectangle lies in a row $i\le K_r$, so its matter factor is $j-1+\beta(K_r+1-i)>0$ or $1-q^{j-1}t^{K_r+1-i}>0$. The constants in \eqref{eq:vac} are nonzero by \eqref{eq:ordinary}. Cancelling them and the rectangle factors leaves one factor $\chi^c_{i,j}-\mu_r$ or $1-\Xi^c_{i,j}/M_r$ for each original box $(i,j)\in Y^c$.
\par
After $N-1$ integrations both polynomials have only one colour. For $\ell(\rho)\le K_N$ the evaluation formulas in the normalization \eqref{eq:Jforms} are \cite{Macdonald:1995}
\begin{equation}\label{eq:principal}
 \begin{aligned}
 h_\rho P_\rho(1^{K_N})&=\prod_{(i,j)\in\rho}\big(j-1+\beta(K_N+1-i)\big),\\
 c_\rho t^{-n(\rho)}P_\rho(\mathsf T_{K_N})
 &=\prod_{(i,j)\in\rho}(1-q^{j-1}t^{K_N+1-i}).
 \end{aligned}
\end{equation}
The last spectral parameter is $\mu_N+\beta K_N$ or $M_Nt^{K_N}$, so the ratio of the two evaluations supplies the factors with $f=N$. In the Macdonald case each original box of $Y^c$ belongs to the first diagram at steps $r=c,\ldots,N-1$. It contributes $\tau^{-1}$ at each such step by \eqref{eq:drop5} and $\sigma_N$ by homogeneity at the final alphabet $\sigma_N\mathsf T_{K_N}$. The net factor is $\sigma_N\tau^{c-N}=\sigma_c$.
\par
Now let $c$ be the first colour with $\ell(Y^c)>n_c$. After $c-1$ steps the first diagram has $K_{c-1}+\ell(Y^c)>K_c$ rows. The off-diagonal terms in \eqref{eq:gen} and \eqref{H} act on the first colour by multiplication, so every first diagram in the triangular expansion contains this one by Section~\ref{sec:ordinary}. The insertion therefore vanishes on the $K_c$ variables of $X_c$. The box $(n_c+1,1)$ of $Y^c$ has content $\mu_c$ or $M_c$, so the product vanishes as well.
\par
The triangular changes of basis \eqref{eq:monic} and \eqref{eq:monicM} have rational coefficients. By Appendix~\ref{app:regular} the coefficients in \eqref{eq:Jforms} are generically nonzero, so dividing by them gives rational averages for the monic polynomials and hence for every polynomial. For fixed generic $\beta>0$ the differences in \eqref{eq:chainparams} and $\mu_N$ are independent coordinates, as are the ratios and $M_N$ for fixed generic $q,t$. Each $n_c$ and $L_r$ can vary independently over all sufficiently large integers, with $\mu_N$ or $M_N$ free. These specializations are Zariski dense, proving uniqueness in each degree.
\end{proof}

\section{A proof of the AGT relation}\label{sec:agt}
The Cauchy kernel pairs two screening averages in opposite colour orders. Its expansion supplies the vector multiplet, while the two averages supply the matter factors.

\subsection{The Cauchy expansion}\label{sec:cauchy}
Let $\mathscr R$ reverse the colour order. For two independent families of power sums $\mathbf p^\pm$, write $\mathbf p_k^\pm=(p_k^{\pm,c})_{c=1}^N$ as column vectors. Let $S_k$ be the upper triangular matrix with diagonal entries $1$ and all entries above the diagonal equal to $1-\tau^k$. The two Cauchy kernels are
\[
 \begin{aligned}
 \mathcal K_4(\mathbf p^+,\mathbf p^-;\zeta)
 &=\exp\left(\beta\sum_{k=1}^\infty\frac{\zeta^k}{k}
       (\mathbf p_k^+)^{\mathrm T}\mathscr R\mathbf p_k^-\right),\\
 \mathcal K_5(\mathbf p^+,\mathbf p^-;\zeta)
 &=\exp\left(\sum_{k=1}^\infty\frac{1-t^k}{k(1-q^k)}\zeta^k
       (\mathbf p_k^+)^{\mathrm T}S_k\mathscr R\mathbf p_k^-\right).
 \end{aligned}
\]
The expansion of $\mathcal K_5$ below is the generalized Cauchy identity of Bourgine, Cassia and Stoyan \cite{Bourgine:2025} with rank $N$ and spectrum $\mathbf A$.
\begin{lemma}\label{lem:cauchy}
In the normalization \eqref{eq:Jforms} the two kernels have the expansions
\begin{align}
 \mathcal K_4(\mathbf p^+,\mathbf p^-;\zeta)
 &=\sum_{\mathbf Y} [(-1)^N\zeta]^{|\mathbf Y|}
 \frac{J_{\mathbf Y}(\mathbf p^+;\mathbf a)\,J_{\mathscr R\mathbf Y}(\mathbf p^-;\mathscr R\mathbf a)}
 {\displaystyle\prod_{c,b=1}^N\mathsf N_{Y^c,Y^b}(a_c-a_b)},\label{eq:cauchy4}\\
 \mathcal K_5(\mathbf p^+,\mathbf p^-;\zeta)
 &=\sum_{\mathbf Y}\left(\frac{\zeta}{t}\right)^{|\mathbf Y|}
 \frac{J^\times_{\mathbf Y}(\mathbf p^+;\mathbf A)\,J^\times_{\mathscr R\mathbf Y}(\mathbf p^-;\mathscr R\mathbf A)}
 {\displaystyle\prod_{c,b=1}^N N_{Y^c,Y^b}(A_c/A_b)}
 \prod_{c,b=1}^N\prod_{(i,j)\in Y^c}\left(-\frac{A_b}{\Xi^c_{i,j}}\right).\label{pairing}
\end{align}
\end{lemma}
\begin{proof}
By homogeneity we may set $\zeta=1$. We first show that each kernel intertwines $\mathcal H_{\mathbf a}$ or $H_{\mathbf A}$ in $\mathbf p^+$ with the same operator in $\mathbf p^-$ at the reversed spectrum $\mathscr R\mathbf a$ or $\mathscr R\mathbf A$. For $\mathcal K_4$ this follows from the ordinary Jack pairing between $\mathbf p^+$ and $\mathscr R\mathbf p^-$. The adjoint of multiplication by $p_l$ is $(l/\beta)\partial_l$, so the adjoint of $p^c_l\partial_{p^b_l}$ is $p^b_l\partial_{p^c_l}$. The diagonal part of \eqref{eq:gen} is self-adjoint, and colour reversal exchanges the two directions of transfer.
\par
Applying the $c$th term of \eqref{H} to $\mathcal K_5$ and dividing by the kernel gives
\[
 A_c\CT_w\exp\left(\sum_{k>0}\frac{1-t^{-k}}{k}
 \left[(S_k^{\mathrm T}\mathbf p_k^+)_c w^k+(S_k\mathscr R\mathbf p_k^-)_c(t/w)^k\right]\right).
\]
Since $\mathscr RS_k\mathscr R=S_k^{\mathrm T}$, the term $N+1-c$ of $H_{\mathscr R\mathbf A}$ acting on $\mathbf p^-$ interchanges the two coefficients. The substitution $w\mapsto t/w$ preserves the constant term.
\par
Expand either kernel in the two eigenbases. A pair of labels $\mathbf Y,\mathscr R\mathbf W$ can occur only if the eigenvalues agree, and comparing the coefficients of $a_c$ or $A_c$ gives $|Y^c|=|W^c|$ for every $c$ by Section~\ref{sec:bases}. Thus the leading products have equal partial sums after colour reversal. Keep only terms of equal degree in each colour of $\mathbf p^+$ and $\mathscr R\mathbf p^-$. The triangular corrections in \eqref{eq:monic} and \eqref{eq:monicM} increase the partial sums on the first side and decrease them on the second, so only the leading products remain. The off-diagonal entries of $S_k$ in $\mathcal K_5$ also make no contribution. Indeed, a term from $(S_k)_{cb}$ with $c<b$ increases $s_j$ on the first side relative to the second by $k$ for $c\le j<b$ and leaves the other sums unchanged. Thus the matching terms of each kernel form the product of $N$ ordinary Cauchy kernels.
\par
The ordinary Cauchy identities therefore force $\mathbf W=\mathbf Y$. To obtain the coefficient, multiply the reciprocal squared norms of the $P_{Y^c}$ and divide by the two leading coefficients in \eqref{eq:Jforms}. The reciprocal squared norm is $h_Y/h'_Y$ for Jack and $c_Y/c'_Y$ for Macdonald \cite{Macdonald:1995}, where
\[
 h'_Y=\prod_{(i,j)\in Y}(A_Y(i,j)+1+\beta L_Y(i,j)),\qquad
 c'_Y=\prod_{(i,j)\in Y}(1-q^{A_Y(i,j)+1}t^{L_Y(i,j)}).
\]
The two orders in \eqref{eq:C} and \eqref{eq:CM} supply every pair $c\ne b$ in the denominators and a factor $-1$ or $-A_b/\Xi^c_{i,j}$ per box for each $b\ne c$. For $b=c$ we use
\[
 \mathsf N_{Y,Y}(0)=(-1)^{|Y|}h_Yh'_Y,\qquad
 \frac{t^{2n(Y)}}{c_Yc'_Y}
 =\frac{\displaystyle\prod_{(i,j)\in Y}(-q^{1-j}t^{i-2})}{N_{Y,Y}(1)}.
\]
This gives $(-1)^N$ per box in \eqref{eq:cauchy4} and supplies the remaining factor $-q^{1-j}t^{i-2}=-A_c/(t\Xi^c_{i,j})$ in \eqref{pairing}.
\end{proof}

\subsection{The instanton part}\label{sec:instanton}
Use masses $\boldsymbol\mu^\pm$ or $\mathbf M^\pm$ in the two averages of Corollary~\ref{th:product}, indicated by the upper and lower rows under the brackets. The second spectrum is reversed, so for $N\ge2$ the two sets of conditions \eqref{eq:chainparams} contradict each other. The first requires $a_r-a_{r+1}=L_r+\beta n_r>0$ and the second the opposite sign. We therefore continue each average to a rational function first. Put
\[
 \mathfrak b_\pm=\frac{\prod_{c=1}^N A_c}{\prod_{f=1}^N M^\pm_f},\qquad
 \sigma^\pm_c=\frac{t}{\mathfrak b_\pm}\tau^{c-N}.
\]
The $a_c$ are Coulomb parameters and $\epsilon_1=-\beta$, $\epsilon_2=1$ specify the $\Omega$-background. In five dimensions $t=q^\beta$, $A_c=q^{a_c}$ and $M^\pm_f=q^{\mu^\pm_f}$.
\begin{cor}\label{cor:instanton}
With instanton counting parameters $\zeta$ and $Q$, the two averages give the instanton sums of $U(N)$ gauge theory with $2N$ flavours term by term \cite{Nekrasov:2016}.
\begin{equation}\label{eq:circleinst}
 \begin{aligned}
 Z_4(\zeta)
 &=\left\langle\mathcal K_4(\mathbf p^+,\mathbf p^-;\zeta)\right\rangle_{\substack{\mathbf a,\boldsymbol\mu^+\\\mathscr R\mathbf a,\boldsymbol\mu^-}}^{(\beta)}\\
 &=\sum_{\mathbf Y} \zeta^{|\mathbf Y|}
   \frac{\displaystyle\prod_{c,f=1}^N\prod_{(i,j)\in Y^c}
    \big[(\mu^+_f-\chi^c_{i,j})(\chi^c_{i,j}-\mu^-_f)\big]}
   {\displaystyle\prod_{c,b=1}^N\mathsf N_{Y^c,Y^b}(a_c-a_b)},
 \end{aligned}
\end{equation}
\begin{equation}\label{agt}
 \begin{aligned}
 Z_5(\zeta)
 &=\left\langle\mathcal K_5(\mathbf p^+,\mathbf p^-;\zeta)\right\rangle_{\substack{\mathbf A,\mathbf M^+\\\mathscr R\mathbf A,\mathbf M^-}}^{(q,t)}\\
 &=\sum_{\mathbf Y} Q^{|\mathbf Y|}
  \frac{\displaystyle\prod_{c,f=1}^N\prod_{(i,j)\in Y^c}
  \big[(1-M^+_f/\Xi^c_{i,j})(1-\Xi^c_{i,j}/M^-_f)\big]}
  {\displaystyle\prod_{c,b=1}^N N_{Y^c,Y^b}(A_c/A_b)},
 \end{aligned}
\end{equation}
where $Q=\zeta\,t\tau^{1-N}/\mathfrak b_-$.\footnote{To recover \eqref{agt} from \cite{Kimura:2021}, set $x_c=A_c$, $\bar\mu_f=\tau^{-1}M_f^+$ and $\mu_f=M_f^-$. Their vector multiplet denominator is $\tau^{N|\mathbf Y|}$ times ours, so the instanton counting parameter is $\Lambda=\tau^N Q$.}
\end{cor}
\begin{proof}
Insert \eqref{eq:box} and \eqref{eq:mbox} in the Cauchy expansions. In \eqref{eq:cauchy4} the sign $(-1)^N$ per box reverses the $N$ factors from the first average. In \eqref{pairing} we use
\[
 \prod_{b=1}^N\left(-\frac{A_b}{\Xi^c_{i,j}}\right)
 \prod_{f=1}^N\left(1-\frac{\Xi^c_{i,j}}{M^+_f}\right)
 =\mathfrak b_+\prod_{f=1}^N\left(1-\frac{M^+_f}{\Xi^c_{i,j}}\right).
\]
The diagram $Y^c$ has colour $N+1-c$ in the second average, so the remaining factor per box is
\begin{equation*}
 \frac{\zeta}{t}\,\sigma^+_c\sigma^-_{N+1-c}\mathfrak b_+
 =\frac{\zeta\,t\tau^{1-N}}{\mathfrak b_-}=Q.
 \tag*{\qedsymbol}
\end{equation*}
\renewcommand{\qedsymbol}{}
\end{proof}

\subsection{The \texorpdfstring{$U(1)$}{U(1)} factor}\label{sec:screening}
The $U(1)$ factor relating the instanton sum to the Toda block \cite{Alday:2010,Wyllard:2009,Awata:2010a} comes from the sum over colours in each mode. Take $(\theta,B_\theta)=(1,\mathscr R)$ in four dimensions and $(\tau^k,S_k\mathscr R)$ in five. Put
\[
 D_\theta=\sum_{j=0}^{N-1}\theta^j,\qquad
 v_\theta=(1,\theta,\ldots,\theta^{N-1})^{\mathrm T},\qquad
 x^\circ=x-\frac{\sum_{c=1}^N x_c}{D_\theta}v_\theta .
\]
Since $B_\theta$ is symmetric and $B_\theta v_\theta=(1,\ldots,1)^{\mathrm T}$,
\[
 x^{\mathrm T} B_\theta y=(x^\circ)^{\mathrm T} B_\theta y^\circ+
              \frac{(\sum_{c=1}^N x_c)(\sum_{c=1}^N y_c)}{D_\theta}.
\]
By \eqref{sub} the colour sums telescope to
\[
 K_N^\pm=\frac{1}{\beta}\sum_{c=1}^N(a_c-\mu^\pm_c)
 \qquad\text{or}\qquad
 d_k(\mathfrak b_\pm)=\frac{1-\mathfrak b_\pm^{-k}}{1-t^{-k}}.
\]
These sums are independent of the integration variables and the identities persist under rational continuation. Factoring out their contribution in Corollary~\ref{cor:instanton} gives
\begin{align}
 \left\langle\mathcal K_4\big((\mathbf p^+)^\circ,(\mathbf p^-)^\circ;\zeta\big)\right\rangle_{\substack{\mathbf a,\boldsymbol\mu^+\\\mathscr R\mathbf a,\boldsymbol\mu^-}}^{(\beta)}
 &=(1-\zeta)^{\beta K_N^+K_N^-/N}Z_4(\zeta),\label{eq:root4}\\
 \left\langle\mathcal K_5\big((\mathbf p^+)^\circ,(\mathbf p^-)^\circ;\zeta\big)\right\rangle_{\substack{\mathbf A,\mathbf M^+\\\mathscr R\mathbf A,\mathbf M^-}}^{(q,t)}
 &=\exp\left(-\sum_{k=1}^\infty\frac{1-t^k}{k(1-q^k)}
   \frac{d_k(\mathfrak b_+)d_k(\mathfrak b_-)}{D_{\tau^k}}\zeta^k\right)Z_5(\zeta).\label{eq:root5}
\end{align}
\par
For $N\ge2$ the left-hand sides of \eqref{eq:root4} and \eqref{eq:root5} are four-point blocks in the standard free-field realization \cite{LeFloch:2022}, with two semi-degenerate fields for $N>2$. Write $X_r^\pm$ for the integration variables in layer $r$ of the two averages and $\mathsf p_k^\pm=(\mathsf p_k^{\pm,c})_{c=1}^N$ for the corresponding vectors in \eqref{sub}. With $C_{rs}=2\delta_{rs}-\delta_{r,s-1}-\delta_{r,s+1}$ we obtain
\[
 (\mathsf p_k^+)^{\mathrm T}\mathscr R\mathsf p_k^-
 =K_N^-p_k(X_1^+)+K_N^+p_k(X_1^-)
 -\sum_{r,s=1}^{N-1}C_{r,N-s}\,p_k(X_r^+)p_k(X_s^-).
\]
This is the interaction in the Dotsenko--Fateev integral for the Toda block \cite{Mironov:2014}. The last term couples the two groups of screening charges, and the first two are their contractions with the semi-degenerate fields. The traceless projection adds the contraction of these two fields with each other, which gives the exponent in \eqref{eq:root4}. The other two fields enter through the exponents $\alpha_r$ of \eqref{eq:domainparams}.\footnote{Let $b^2=\beta$ and $\sum_{c=1}^Na_c=0$, and denote by $\alpha^\pm_r$ the exponents of the two averages. With simple roots $e_r$, fundamental weights $\omega_r$ and Weyl vector $\rho$, the momenta $\eta_1,\ldots,\eta_4$ at $0,\zeta,1,\infty$ are fixed by $b(\eta_1,e_r)=\alpha^+_r-1$, $b\eta_2=-\beta K_N^+\omega_{N-1}$, $b\eta_3=-\beta K_N^-\omega_1$ and $b(\eta_4,e_{N-r})=\alpha^-_r-1$. The intermediate momentum is $(b-b^{-1})\rho+b^{-1}\mathbf a$.}
\par
In five dimensions the same computation with $S_k\mathscr R$ gives the contraction of the screening currents with the semi-degenerate primary fields $V^1_{\mathfrak b_-}(1)\,V^{N-1}_{\mathfrak b_+}\big(\zeta t/(\mathfrak b_+\mathfrak b_-)^{1/2}\big)$ of the $q$-deformed $\mathcal W_N$ algebra \cite{Awata:2010b}. Their screening integral defines the five-dimensional block.
\par
The screening integrals are the real and Jackson integrals of Section~\ref{sec:domains}, whose averages equal the rational ones by \eqref{eq:selberg_eq} and \eqref{js:functional}. At each order in $\zeta$ the averages are rational by Corollary~\ref{th:product}. So is the Toda block, since with a semi-degenerate field the descendant three-point functions are uniquely determined by the primary one \cite{LeFloch:2022}. Thus \eqref{eq:root4} and \eqref{eq:root5} give the AGT relation for generic values.

\section{Rank reduction as Higgsing}\label{sec:higgs}
In the instanton sums \eqref{eq:circleinst} and \eqref{agt}, each tuple $\mathbf Y=(Y,W,Y^3,\ldots,Y^N)$ labels a $U(N)$ fixed point. A single fundamental Higgs field accounts for the rank reduction, the rectangle for the empty insertion and the matter factor of each box in Theorem~\ref{th:drop}.
\par
On $\mathbb C^2$ give $x,y$ the weights $\epsilon_1,\epsilon_2$. Consider a fundamental field of flavour weight $\mu$ with holomorphic profile
\[
 \Phi(x,y)=(x^m,-y^L,0,\ldots,0)^{\mathrm T}.
\]
Equivariance of this position-dependent vev \cite{Gaiotto:2013} requires both nonzero components to have the flavour weight. Thus
\[
 a_1+m\epsilon_1=a_2+L\epsilon_2=\mu,\qquad a'=a_1+a_2-\mu .
\]
Here $a'$ is the weight left after removing the line of weight $\mu$. In five dimensions we have $A_1t^{-m}=A_2q^L=M$ and $A'=A_1A_2/M$. These are the relations in \eqref{eq:tuning}.
\par
Away from its zero locus the field has stabilizer $U(N-1)$. To describe the quotient at the origin, put $\mathcal O=\mathbb C[x,y]$ and let $I_Y$ be the monomial ideal whose missing monomials are $x^{i-1}y^{j-1}$ for $(i,j)\in Y$. Write $e_z$ for a generator of weight $z$.
\par
At the fixed point $\mathbf Y$ the field defines a map from $\mathcal O e_\mu$ to $\bigoplus_{c=1}^N I_{Y^c}e_{a_c}$ precisely when $x^m\in I_Y$ and $y^L\in I_W$. These conditions give the bounds $\ell(Y)\le m$ and $W_1\le L$ in Theorem~\ref{th:drop}. For the first two colours the equivariant exact sequence below identifies the quotient by the image of $\Phi$.
\begin{equation}\label{eq:quotient}
 0\longrightarrow\mathcal O e_\mu
 \xrightarrow{\ (x^m,-y^L)\ }
 I_Y e_{a_1}\oplus I_W e_{a_2}
 \xrightarrow{\ (y^L,\,x^m)\ }
 I_{\widetilde Y} e_{a'}\longrightarrow0 .
\end{equation}
Both maps preserve weights by \eqref{eq:tuning}. Since $x^m$ and $y^L$ are coprime, every relation $y^L f+x^m g=0$ has the form $(f,g)=h(x^m,-y^L)$ with $h\in\mathcal O$.
\par
In each row of $y^L I_Y+x^m I_W$, consider the missing powers of $y$. For $i\le m$ their exponents are $0,\ldots,L+Y_i-1$. In row $m+i$ the second summand contains all powers with exponent at least $W_i$, and the first adds none below $W_i$ since $W_i\le L$. These are exactly the rows of $\widetilde Y$ in \eqref{eq:merge}. Thus the merged colour carries $I_{\widetilde Y}$ of colength $mL+|Y|+|W|$, and the remaining colours are unchanged.
\par
For the empty insertion the ideal is $(y^L,x^m)$, with $mL$ missing monomials at the origin. This is the rectangle in \eqref{eq:vac}. If either exponent vanishes, a component of the field is constant and the background charge vanishes.
\par
Fluctuations of the fundamental field involve all $N$ colours. The modes missing relative to the vacuum form the space
\[
 \bigoplus_{c=1}^N (\mathcal O/I_{Y^c})e_{a_c-\mu}.
\]
For each $(i,j)\in Y^c$ the monomial $x^{i-1}y^{j-1}e_{a_c-\mu}$ has weight $\chi^c_{i,j}-\mu$. In multiplicative weights the space has character $\mathsf K_{\mathbf Y}/M$. Its equivariant Euler factors in four and five dimensions are
\[
 \prod_{c=1}^N\prod_{(i,j)\in Y^c}(\chi^c_{i,j}-\mu)\qquad\text{or}\qquad
 \prod_{c=1}^N\prod_{(i,j)\in Y^c}(1-\Xi^c_{i,j}/M),
\]
the matter factors in Theorem~\ref{th:drop}.
\par
We now compare the vector multiplet denominators at ranks $N$ and $N-1$. Write $S=\sum_{c=1}^N A_c$ and $S'=A'+\sum_{c=3}^N A_c$. The character of a product of factors $1-x$ is the sum of the weights $x$ with multiplicity. A star inverts the weights. We use the product formula of Bourgine, Cassia and Stoyan \cite{Bourgine:2025} with $(q_1,q_2)=(t^{-1},q)$. Taking the character at a formal ratio $z$ and then summing at $z=A_c/A_b$ over all colour pairs gives the character $\mathcal V(S,\mathsf K_{\mathbf Y})$ of the denominator in \eqref{agt} (see also \cite{Nekrasov:2016}), where
\[
 \mathcal V(S,K)=SK^*+\tau^{-1}KS^*-\kappa KK^*.
\]
At the tuned parameters $\kappa\mathsf K_{\mathbf R}=A'-A_1-A_2+M$, so $S'-\kappa\mathsf K_{\mathbf R}=S-M$. Using $\mathsf K_{\widetilde{\mathbf Y}}=\mathsf K_{\mathbf R}+\mathsf K_{\mathbf Y}$ from \eqref{eq:multiset} and $\kappa^*=\tau\kappa$, we subtract the contribution of the empty insertion to obtain
\begin{equation}\label{eq:higgschar}
 \mathcal V(S',\mathsf K_{\widetilde{\mathbf Y}})-\mathcal V(S',\mathsf K_{\mathbf R})
   =\mathcal V(S,\mathsf K_{\mathbf Y})-(\mathsf K_{\mathbf Y}/M)^*-\tau^{-1}(\mathsf K_{\mathbf Y}/M).
\end{equation}
Each missing mode of weight $\Xi^c_{i,j}/M$ thus enters twice, once through its dual and once with its weight multiplied by $\tau^{-1}$. The factors removed from the vector multiplet denominator are $1-M/\Xi^c_{i,j}$ and $1-\Xi^c_{i,j}/(\tau M)$, or $\mu-\chi^c_{i,j}$ and $\chi^c_{i,j}-\mu+\varepsilon$ in additive weights. In the $(+,-)$ order of \eqref{eq:circleinst} and \eqref{agt} these are the matter factors for the masses $(\mu,\mu-\varepsilon)$ or $(M,\tau M)$.
\par
Let $\varpi_N(\mathbf Y)$ denote the summand in \eqref{eq:circleinst} or \eqref{agt}, using the same products at rank one. At rank $N$ we add this pair to $N-1$ fixed masses of each sign, whose rectangle factors cancel by \eqref{eq:multiset}. In five dimensions $A_1A_2=MA'$ gives $\mathfrak b_-^{(N)}=\tau^{-1}\mathfrak b_-^{(N-1)}$, so $Q$ is unchanged at fixed $\zeta$. Since $|\widetilde{\mathbf Y}|-|\mathbf R|=|\mathbf Y|$, the powers of $\zeta$ or $Q$ agree on both sides. For $\ell(Y)\le m$, $W_1\le L$ and the spectra \eqref{eq:tuning} we obtain
\begin{equation}\label{eq:weightratio}
 \varpi_N(\mathbf Y)=
 \frac{\varpi_{N-1}(\widetilde{\mathbf Y})}{\varpi_{N-1}(\mathbf R)}.
\end{equation}
The denominator removes the weight of the background instantons, so the empty insertion has weight one.
\par
The diagrams $\widetilde Y$ obtained in this way contain the rectangle $(L^m)$ but not the box $(m+1,L+1)$. These are the large-hook conditions of intersecting-defect Higgsing \cite{Pan:2017}, \cite{Kimura:2021}. The full Higgs residue also requires the perturbative factors and a contour prescription.

\section{Proof of the rank reduction theorem}\label{sec:proof}
We first show that the integral intertwines the operators at the two ranks. Orthogonality on the circle and the Higgsing identity \eqref{eq:higgschar} then fix the coefficient.

\subsection{Ordinary Jack and Macdonald polynomials}\label{sec:ordinary}
Use the dual basis $Q_Y=b_YP_Y$, with $b_Y=h_Y/h'_Y$ for Jack and $b_Y=c_Y/c'_Y$ for Macdonald. Write $\|P_Y\|_{m,\circ}^2$ for the integral of $P_Y(Z)P_Y(Z^{-1})$ in \eqref{eq:edge} or \eqref{eq:medge} at $X=0$, $L=0$. For $\ell(Y)\le m$ we have $(z_1\cdots z_m)^LP_Y(Z)=P_\rho(Z)$ with $\rho=(L+Y_1,\ldots,L+Y_m)$. The Cauchy expansion in $X,Z^{-1}$ and orthogonality on the circle give
\begin{equation}\label{eq:ordinary}
 \mathcal I_{m,L}^{(\beta)}[Q_Y(Z)](X)
 =b_Y\,\|P_Y\|_{m,\circ}^2\,Q_\rho(X).
\end{equation}
The same holds for $\mathcal I_{m,L}^{(q,t)}$ with Macdonald polynomials. Since $\|P_\rho\|_{m,\circ}=\|P_Y\|_{m,\circ}$, the coefficient relative to the empty insertion is \cite{Macdonald:1995}
\begin{equation}\label{eq:circle-norm}
 b_Y\frac{\|P_Y\|_{m,\circ}^2}{\|1\|_{m,\circ}^2}
 =\begin{cases}
 \displaystyle\prod_{(i,j)\in Y}\frac{j-1+\beta(m+1-i)}{j+\beta(m-i)}
 &\text{for Jack},\\[7pt]
 \displaystyle\prod_{(i,j)\in Y}\frac{1-q^{j-1}t^{m+1-i}}{1-q^jt^{m-i}}
 &\text{for Macdonald}.
 \end{cases}
\end{equation}
Multiplication by a symmetric function can only add boxes to a diagram. Indeed, the elementary symmetric functions generate the ring, and each adds a vertical strip by the Pieri rule \cite{Macdonald:1995}. For both scalar products the adjoint of multiplication by $p_l$ is a nonzero multiple of $\partial_{p_l}$, so differentiation with respect to a power sum can only remove boxes. We also use
\[
 Q_\xi Q_\eta=Q_{\xi\cup\eta}+\sum_{\delta\succ\xi\cup\eta}r_\delta Q_\delta,
\]
where $\xi\cup\eta$ is the sorted union of the parts and $\succ$ denotes strict dominance. Indeed, ordinary duality sends $Q_\lambda$ to $P_{\lambda'}$ with inverted Jack parameter or interchanged $q,t$ \cite{Macdonald:1995}. The top term of $P_{\xi'}P_{\eta'}$ is $P_{\xi'+\eta'}$ with coefficient one, and conjugation reverses dominance.

\subsection{Intertwining relations}\label{sec:shift}
\begin{lemma}\label{lem:intertwining}
Take the spectra \eqref{eq:tuning} and make the substitution \eqref{eq:localsub} after applying the operators on the left. The operators on the right act on $p(X)$ or $p(\sigma'X)$ as the first colour. For every polynomial $f$ in $\mathbf p$ we have
\begin{align}
 \mathcal I_{m,L}^{(\beta)}[\mathcal H_{\mathbf a} f]
 &=\left(\mathcal H_{\mathbf a'}
       -\sum_{i=1}^m\sum_{j=1}^L(a'+j-1-\beta(i-1))\right)\mathcal I_{m,L}^{(\beta)}[f] ,
       \label{eq:inter4}\\
 \mathcal I_{m,L}^{(q,t)}[H_{\mathbf A}f]
 &=(M+H_{\mathbf A'})\mathcal I_{m,L}^{(q,t)}[f] .\label{eq:inter5}
\end{align}
\end{lemma}
\begin{proof}
We begin with two colours. Since the $p_k(X)$ are independent up to any given degree for sufficiently many variables, we may work with $X=(x_1,\ldots,x_{m'})$ for arbitrary $m'$.
\par
For Jack polynomials write $\mathcal H_s^X=\mathscr D_X+sD_X$ for the one-colour operator on $X$. For polynomials in the first colour alone, \eqref{eq:ordinary} gives \eqref{eq:inter4} since the translated boxes retain their contents. Jack polynomials with more than $m$ rows vanish on $Z$, and both sides are zero. The two-colour ring is generated by the power sums of the first colour and $g_l=p^1_l+p^2_l$. Under \eqref{eq:localsub}, $g_l$ becomes $p_l(X)$ and can be pulled out of the integral. By induction on the number of $g_l$ factors it therefore suffices to prove
\[
 [\mathcal H_{a'}^X,p_l(X)]\,\mathcal I_{m,L}^{(\beta)}[f](X)
 =\mathcal I_{m,L}^{(\beta)}\big[\, [\mathcal H_{\mathbf a},g_l]f\,\big](X).
\]
With $R_l^X=\sum_{J=1}^{m'} x_J^{l+1}\partial_{x_J}$, \eqref{eq:cut} gives
\[
 [\mathcal H_{a'}^X,p_l(X)]/l=R_l^X+(a'+\varepsilon(l-1)/2)p_l(X)+
             \tfrac\beta2\sum_{j=1}^{l-1}p_j(X)p_{l-j}(X).
\]
Differentiate with $R_l^X$ and integrate by parts on the circles in \eqref{eq:edge}. With $z_I=Re^{\mathrm i\theta_I}$ the operator $R_l^Z$ acts as $\sum_I z_I^l\partial_{\theta_I}/\mathrm i$ and has divergence $l p_l(Z)$ in the angular measure. The density is periodic and vanishes at collisions. Differentiating a collision factor gives $O(|\theta_I-\theta_J|^{2\beta-1})$, locally integrable for $\beta>0$.
\par
On the polynomial, $R_l^X+R_l^Z$ acts as $\sum_{c=1}^2\sum_{j>0}j p^c_{j+l}\partial_{p^c_j}$. For the density we use $|1-z_I/z_J|^2=(1-z_I/z_J)(1-z_J/z_I)$ and
\[
 (s^{l+1}\partial_s+w^{l+1}\partial_w)\log(1-s/w)
   =\sum_{j=1}^l s^j w^{l-j}.
\]
In the sum over ordered pairs $(z_I,z_J)$, excluding $I=J$ subtracts $\beta l p_l(Z)$. With $p_0(Z)=m$, the pairs $(x_J,z_I)$, the powers $z_I^L$ and the divergence bring the total multiplier to
\[
 (L+\varepsilon l)p_l(Z)+\beta\sum_{j=1}^l\big(p_j(Z)-p_j(X)\big)p_{l-j}(Z).
\]
Separating the term $j=l$ and using $L+\beta m=a_1-a_2$ and $a'-\beta m=a_2$, we recover $[\mathcal H_{\mathbf a},g_l]/l$ after adding the multiplication terms in the commutator. In particular, $\varepsilon l p_l(Z)$ comes from the mixing term in \eqref{eq:gen}.
\par
For Macdonald polynomials put $C(z)=(tz;q)_\infty/(z;q)_\infty$ and
\[
 \mathcal B(X,s)=\prod_{J=1}^{|X|}\frac{1-t^{-1}s x_J}{1-s x_J}.
\]
In the two terms of \eqref{H} set $s=\sigma w$ and $s=\sigma'w$, respectively. Since $\sigma'=\tau\sigma$, their exponential factors become $\mathcal B(Z,s)$ and $\mathcal B(X,s)/\mathcal B(Z,s)$. Enlarging the contour for the first term past $s=1/z_I$ leaves the constant term $A_1t^{-m}f=Mf$ at infinity.
\par
For the reduced operator use $s=\sigma'w$ and expand $\prod_{I,J}C(x_J/z_I)$ in the power sums of $X$. By homogeneity only finitely many degrees survive integration against $f$. The shift $p_l(X)\mapsto p_l(X)+(q^l-1)s^{-l}$ acts on $f$ as in the second term and multiplies the kernel by
\[
 \prod_{I=1}^m\frac{1-1/(s z_I)}{1-t/(s z_I)}
 =\frac{t^{-m}}{\mathcal B(Z,s)}.
\]
Since $A't^{-m}=A_2$, this gives the same rational function of $s$ as the second term of \eqref{H}. In \eqref{H} we expand at zero. For the reduced operator both series converge absolutely on $|s|R>1$, $|s x_J|<1$ for all $J$, so we take the constant term there under the integral. Moving between the contours crosses only $s=t/z_I$.
\par
With the minus sign from enlarging the contours, the residues with measure $ds/s$ at $s=1/z_I$ and $s=t/z_I$ multiply the shifted polynomials by
\[
 A_1(1-t^{-1})\mathcal B_+(z_I),\qquad
 A_2(1-t)\mathcal B_-(z_I)\mathcal B(X,t/z_I),\qquad
 \mathcal B_\pm(z_I)=\prod_{\substack{1\le J\le m\\J\ne I}}\frac{z_I-t^{\mp1}z_J}{z_I-z_J}.
\]
In the first residue substitute $z_I/q$ for $z_I$. This restores the first set of power sums and adds $(q^l-1)(\sigma z_I/q)^l$ to the $l$th power sum of the second colour. This matches the shift in the second residue since $\sigma'/t=\sigma/q$. For the density $\omega$ relative to logarithmic measure,
\[
 \frac{\omega(z_I/q)}{\omega(z_I)}\mathcal B_+(z_I/q)
 =q^{-L}t^{1-m}\mathcal B_-(z_I)\mathcal B(X,t/z_I).
\]
Here $C(qx)/C(x)=(1-x)/(1-tx)$, and each $z_J$ with $J\ne I$ contributes $t^{-1}(1-tz_J/z_I)/(1-z_J/z_I)$. The substitution changes the radius from $R$ to $qR$. Multiply the right side by $\omega(z_I)$. The Vandermonde zero removes the pole at $z_I=z_J$, and the numerator of $\mathcal B_-$ removes the first inward pole at $z_I=tz_J$. The next has modulus $qtR<qR$. All poles of $C(qx_J/z_I)$ lie inside the smaller circle. We can therefore return to the original contour. The two residues cancel because $A_1(1-t^{-1})q^{-L}t^{1-m}+A_2(1-t)=0$. This proves \eqref{eq:inter5} for two colours.
\par
For $c\ge3$ the terms involving the first two colours in \eqref{eq:gen} contain only $(p^1_{l}+p^2_{l})\partial_{p^c_{l}}$. In \eqref{H} the corresponding part of the exponent uses $(1-\tau^l)(p^1_{l}+p^2_{l})$. By \eqref{eq:localsub} the sum $p^1_l+p^2_l$ is independent of $Z$. The derivative or shift of colour $c$ commutes with integration. Thus the term for colour $c$ becomes that for colour $c-1$ in the reduced operator. This proves both identities.
\end{proof}

\subsection{Identification of the eigenfunction}\label{sec:separate}
At the spectra \eqref{eq:tuning} the monic polynomials \eqref{eq:monic} and \eqref{eq:monicM} are regular for generic choices of the remaining parameters by Appendix~\ref{app:regular}. Lemma~\ref{lem:intertwining} gives the reduced eigenvalue equation for their integrals.
\par
For Macdonald polynomials, $\kappa\mathsf K_{\mathbf R}=A'-A_1-A_2+M$ by summing over the rectangle. Thus \eqref{eq:inter5} and \eqref{eq:multiset} give the eigenvalue $\mathcal E^\times_{\widetilde{\mathbf Y}}$ at $\mathbf A'$. For generic $q,t,\mathbf A'$ the coefficient of each spectral parameter determines the corresponding diagram by the powers of $q,t$. The spectrum is therefore simple, and the integral is proportional to the reduced eigenfunction labelled by $\widetilde{\mathbf Y}$.
\par
For Jack polynomials \eqref{eq:inter4} and \eqref{eq:multiset} give the energy $\mathcal E_{\widetilde{\mathbf Y}}$ at $\mathbf a'$. This energy need not determine the diagrams. For instance, $(4,1,1)$ and $(3,3)$ both have energy $6a'+6-3\beta$ in the first colour.
\par
Rotating $X$ and $Z$ together leaves the kernel invariant, and $\prod_{i=1}^m z_i^L$ has degree $mL$. Thus the integral of the product labelled by $\mathbf W$ has degree $mL+|W^1|+|W^2|$ in $X$, with all later colour degrees unchanged. The new partial sums are
\[
 s'_j=mL+s_{j+1}(\mathbf W),\qquad 1\le j\le N-2.
\]
Only transfers from the second colour to the first preserve the minimal values $s'_j=mL+s_{j+1}(\mathbf Y)$. Any transfer from colour $c\ge3$ would increase $s_{c-1}$, which cannot decrease in later steps. The later colours therefore contribute only $\prod_{c=3}^N Q_{Y^c}[p^c]$, and their diagonal eigenvalues cancel from the recursion. It remains to identify the ordinary Jack polynomial in $X$.
\par
In the two-colour Jack recursion, $p^1_l\partial_{p^2_l}$ transfers boxes from the second diagram to the first. Thus every product $Q_\xi[p^1]Q_\eta[p^2]$ satisfies $\xi\supseteq Y$ and $\eta\subseteq W$. Taylor expansion in the $p_l(Z)$ likewise expresses $Q_\xi(Z)Q_\eta[p(X)-p(Z)]$ as a linear combination of products $Q_\gamma(Z)Q_\theta(X)$ with $\gamma\supseteq\xi$ and $\theta\subseteq\eta$. If $\ell(\gamma)\le m$, \eqref{eq:ordinary} and the product rule in Section~\ref{sec:ordinary} show that each resulting partition $\delta$ satisfies
\[
 \delta\succeq (L+\gamma_1,\ldots,L+\gamma_m)\cup\theta
 \succeq (L+Y_1,\ldots,L+Y_m,W_1,W_2,\ldots)=\widetilde Y.
\]
For the second inequality, $\theta_1\le L$ and the first $m$ partial sums can only increase. At $m+j$ the difference of the partial sums is $\sum_{i>j}(W_i-\theta_i)$ by equality of total degrees. Moving a box from row $j$ to row $i<j$ of a partition $\lambda$ raises the energy by $\lambda_i-\lambda_j+1+\beta(j-i)>0$. Such moves generate dominance, so only $\widetilde Y$ can occur.
\par
Increasing any of the partial sums changes the degree of at least one later colour. Its independent spectral parameter separates the diagonal eigenvalue from the required one, so the triangular equations determine the remaining coefficients. Thus the integral is proportional to the reduced monic eigenfunction with label $\widetilde{\mathbf Y}$.

\subsection{The coefficient}\label{sec:scalar}
To contribute to the leading product, a term must leave the later diagrams unchanged. Triangularity then forces every correction to have first-colour degree greater than $|Y|$. Any positive degree in $Z$ from the second factor also raises the $Z$-degree above $|Y|$. By \eqref{eq:ordinary} the first $m$ rows then contain more than $mL+|Y|$ boxes, and multiplication in $X$ cannot remove any of them.
\par
Before rescaling, we therefore integrate $Q_Y(Z)$ and multiply the result by $Q_W(X)$. Since $\rho\cup W=\widetilde Y$, the product rule in Section~\ref{sec:ordinary} gives $[Q_{\widetilde Y}]Q_\rho Q_W=1$. By \eqref{eq:ordinary} the coefficient relative to the empty insertion is precisely \eqref{eq:circle-norm}. In the Macdonald case the scales contribute
\[
 \frac{\sigma^{|Y|}(\sigma')^{|W|}}{(\sigma')^{|\widetilde Y|}}
   =(\sigma')^{-mL}\tau^{-|Y|}.
\]
\par
To express the result in the normalization of \eqref{eq:vac}, multiply by the leading coefficients of \eqref{eq:Jforms} for $\mathbf Y$ and $\mathbf R$ and divide by that for $\widetilde{\mathbf Y}$, all in the $Q$ basis. Passing from $P$ to $Q$ replaces $h_\lambda,c_\lambda$ by $h'_\lambda,c'_\lambda$ in \eqref{eq:C} and \eqref{eq:CM}. In the Macdonald case the hook and Nekrasov factors in each leading coefficient give
\[
 C^+_{\mathbf Y}(\mathbf A)=
 \prod_{c=1}^N c'_{Y^c}\prod_{1\le c<b\le N}N_{Y^c,Y^b}(A_c/A_b).
\]
In \eqref{eq:higgschar} take $\deg q=1$, $\deg t=\deg A_2=0$ and $\deg A_c=-(c-2)B$ for $c\ge3$, with $B$ larger than all absolute $q$-exponents after \eqref{eq:tuning}. Retain only weights of strictly positive degree. For equal colours the two products in \eqref{nek0} have $q$-exponents $j-Y_i^c\le0$ and $Y_i^c-j+1>0$, so only the factors of $c'_{Y^c}$ remain. For distinct colours this selects the factors with the earlier colour first. For the first two colours this follows from $A_1/A_2=q^Lt^m$ and $W_1\le L$, and for all other pairs from the choice of $B$. Thus each vector multiplet character contributes the character of the corresponding $C^+$.
\par
For $x=\Xi^c_{i,j}$ the two subtracted weights in \eqref{eq:higgschar} are $M/x$ and $\tau^{-1}x/M$. For $c=1$ only $\tau^{-1}x/M=q^jt^{m-i}$ has positive degree, and for $c\ge2$ only $M/x$ does. Returning to products gives
\begin{equation}\label{eq:positive}
 \frac{C^+_{\mathbf Y}(\mathbf A)\,C^+_{\mathbf R}(\mathbf A')}
      {C^+_{\widetilde{\mathbf Y}}(\mathbf A')}
 =
 \prod_{(i,j)\in Y}(1-q^jt^{m-i})
 \prod_{c=2}^N\prod_{(i,j)\in Y^c}(1-M/\Xi^c_{i,j}).
\end{equation}
The first product cancels the denominator in \eqref{eq:circle-norm}, leaving $1-\Xi^1_{i,j}/M$ for each box of $Y$.
\par
The remaining monomials in \eqref{eq:CM} and \eqref{eq:Jforms} contribute $-x/M$ per box of weight $x=\Xi^c_{i,j}$ with $c\ge2$. For $W$ this follows from $n(\widetilde Y)-n((L^m))-n(Y)-n(W)=m|W|$, which changes $-x/A_1$ to $-t^m x/A_1=-x/M$. For $c\ge3$ the ratio is $(-x/A_1)(-x/A_2)/(-x/A')=-x/M$ since $A_1A_2=MA'$. Thus every factor in the second product becomes
\[
 -\frac{x}{M}\left(1-\frac{M}{x}\right)=1-\frac{x}{M},
\]
proving \eqref{eq:drop5}.
\par
For the Jack coefficient set $A_c=q^{a_c}$ and $t=q^\beta$. Replacing each factor $1-q^y$ by $y$ takes $N_{Y,W}(q^x)$ to $\mathsf N_{Y,W}(x)$. Both sides of \eqref{eq:positive} have the same net number of factors, so dividing each by $1-q$ and letting $q\to1$ gives
\[
 \prod_{(i,j)\in Y}\big(j+\beta(m-i)\big)
 \prod_{c=2}^N\prod_{(i,j)\in Y^c}(\mu-\chi^c_{i,j}).
\]
Again the first product cancels the denominator in \eqref{eq:circle-norm}. The signs in \eqref{eq:C} leave one minus sign per box of colours $c\ge2$, giving $\chi^c_{i,j}-\mu$ for every box and proving \eqref{eq:drop4}.
\par
For fixed $m,L$, \eqref{eq:ordinary} and \eqref{eq:circle-norm} show that the integral of any polynomial, divided by $\|1\|_{m,\circ}^2$, is rational in the continuous parameters. The triangular recursions are rational as well. Thus the identities extend to every regular specialization of \eqref{eq:tuning}, as stated in Theorem~\ref{th:drop}.

\section{Selberg and Jackson integrals}\label{sec:domains}
We can vary the exponents continuously at fixed screening numbers by passing from the circular averages to real $A_{N-1}$ Selberg integrals \cite{Warnaar:2009,Albion:2021} or Jackson sums \cite{Warnaar:2009}. Fix $0=K_0\le K_1\le\cdots\le K_{N-1}$ and write $\mathbf K=(K_1,\ldots,K_{N-1})$. For $\beta>0$ and $\alpha_1,\ldots,\alpha_{N-1},v\in\mathbb C$ set $K_N=-v/\beta$ and $n_c=K_c-K_{c-1}$. In \eqref{sub} take $X_0=\varnothing$ and specify $X_N$ by its power sums. The parameters are
\begin{equation}\label{eq:domainparams}
 \begin{aligned}
  a_c-\mu_c&=\beta n_c, & \mu_r-\mu_{r+1}&=\alpha_r-\beta, & p_k(X_N)&=K_N,\\
  A_c/M_c&=t^{n_c}, & M_r/M_{r+1}&=q^{\alpha_r}/t, & p_k(X_N)&=\frac{1-\mathfrak b^k}{1-t^k}.
 \end{aligned}
\end{equation}
The overall shift $\mu_N$ and scale $M_N\ne0$ are arbitrary. In five dimensions $0<q<1$, $t=q^\beta$ and $\mathfrak b=t^{K_N}=q^{-v}$ in \eqref{eq:scales}. We normalize each integral by its nonzero value on $1$.

\subsection{The real Selberg integral and the MMZ factorization}\label{sec:real}
Order the variables of each $X_r$ from smallest to largest in $(0,1)$. For adjacent layers $Z=X_r=(z_1,\ldots,z_m)$ and $X=X_{r+1}=(x_1,\ldots,x_{m'})$ put $b_i=\#\{j:x_j<z_i\}$. The chamber map $i\mapsto b_i+1$ of \cite{Albion:2021} gives the weight
\begin{equation}\label{eq:sine}
 \omega_\beta(X,Z)=
 \begin{cases}
 \displaystyle\prod_{i=1}^{m}
 \frac{\sin\big(\pi\beta(m'-m+i-b_i)\big)}{\sin\big(\pi\beta(m'-m+i)\big)},
       &z_i<x_{m'-m+i}\ \text{for every }i,\\[6pt]
 0,&\text{otherwise}.
 \end{cases}
\end{equation}
The real Selberg integral is
\[
\begin{aligned}
 \mathcal I_{\mathbf K,\boldsymbol\alpha,v}^{(\beta;\mathrm S)}[f]
 &=\int_{\substack{0<x_{r,1}<\cdots<x_{r,K_r}<1\\1\le r\le N-1}}
   f(X_1,\ldots,X_{N-1})\\
 &\quad\times\prod_{r=1}^{N-1}\Bigg[
     \prod_{i=1}^{K_r}\left(x_{r,i}^{\alpha_r-1}dx_{r,i}\right)
     \prod_{1\le i<j\le K_r}|x_{r,i}-x_{r,j}|^{2\beta}
   \Bigg]\\
 &\quad\times\prod_{i=1}^{K_{N-1}}(1-x_{N-1,i})^v
   \prod_{r=1}^{N-2}\Bigg[
     \omega_\beta(X_{r+1},X_r)
     \prod_{i=1}^{K_r}\prod_{j=1}^{K_{r+1}}|x_{r,i}-x_{r+1,j}|^{-\beta}
   \Bigg].
\end{aligned}
\]
\begin{prop}\label{th:selberg}
For generic parameters in the domain of absolute convergence, every polynomial $f$ in the power sums satisfies
\begin{equation}\label{eq:selberg_eq}
 \left\langle f(\mathsf p)\right\rangle_{\mathbf K,\boldsymbol\alpha,v}^{(\beta;\mathrm S)}
 =\left\langle f(\mathbf p)\right\rangle_{\mathbf a,\boldsymbol\mu}^{(\beta)}.
\end{equation}
In particular, \eqref{eq:box} gives the average of a generalized Jack polynomial.
\end{prop}
The sine factors in \eqref{eq:sine} come from the two sides of the cut when we collapse the circles onto the positive real axis. Appendix~\ref{app:real} carries this out for one layer at a time and continues the iterated identity to the domain of absolute convergence.
\par
MMZ leave the contour of their averages \cite{Mironov:2014} unspecified. With the chamber weights \eqref{eq:sine}, they coincide with the two averages in \eqref{eq:circleinst}. By \eqref{eq:selberg_eq} and \eqref{eq:box} they satisfy the conjectured products \cite{Mironov:2014} in the normalization \eqref{eq:Jforms}. Here $\sum_{c=1}^Na_c=0$, their masses are $-\mu^\pm_f$ and their colours are counted in the opposite order.\footnote{In \cite{Mironov:2014} the interior differences in (9) and (10) should have the opposite sign, so that the arguments add up to $K_N^\pm$. The two masses in $u_-^a$ of Appendix~A should be interchanged, and the product in (10) should start at $f=N+1$.} For $N=2$ this recovers \cite{Chen:2026}, up to normalization and the order of the colours.
\par
At $\beta=1$ the generalized Jack polynomials reduce to products of Schur functions, and \eqref{eq:selberg_eq} with \eqref{eq:box} recovers \cite{Albion:2021}, where $(n,\gamma,\beta)$ stands for our $(N-1,\beta,1+v)$. The extension of that theorem to generic $\beta$ was left open in \cite{Albion:2021}, where the product of ordinary Jack polynomials was found not to work. The generalized Jack polynomials give such an extension for arbitrary partitions. When the last partition is empty, the average of the monic polynomial $\mathcal J_{\mathbf Y}$ is the product in \cite{Albion:2021}.

\subsection{The Jackson lattice}\label{sec:jackson}
Set $u_r=q^{\alpha_r}$ and $X_r=\mathsf T_{K_r}(\lambda^{(r)})$, where $\mathsf T_j(\rho)=(q^{\rho_i}t^{j-i})_{i=1}^j$. Up to a common factor we use Warnaar's weights \cite{Warnaar:2009} with $(n,\gamma,\beta_r,\alpha)=(N-1,\beta,\alpha_r,1+v)$.
\par
Write $(d;q,t)_\lambda=\prod_{i=1}^{\ell(\lambda)}(dt^{1-i};q)_{\lambda_i}$ and $(u;q)_{-l}=1/(uq^{-l};q)_l$ for $l>0$. For $0\le m\le m'$ set
\begin{equation}\label{js:weights}
\begin{aligned}
 \mathsf h_m(\lambda;d)&=\frac{t^{2n(\lambda)}(t^m;q,t)_\lambda(d;q,t)_\lambda}{c_\lambda c'_\lambda}
  =P_\lambda(\mathsf T_m)\frac{t^{n(\lambda)}(d;q,t)_\lambda}{c'_\lambda},\\
 \mathsf R_{m,m'}(\lambda,\nu)&=
 \prod_{i=1}^m\prod_{j=1}^{m'}
 \frac{(q t^{j-i+m-m'-1};q)_{\lambda_i-\nu_j}}
      {(q t^{j-i+m-m'};q)_{\lambda_i-\nu_j}} .
\end{aligned}
\end{equation}
Set $\mathsf R_{m,m'}(\lambda,\nu)=0$ unless $\lambda_i\ge\nu_{i+m'-m}$ for all $i\le m$. Cancel common factors in each row before specialization. With $\theta_r=qt^{K_r-1}$ for $r<N-1$ and $\theta_{N-1}=q^{1+v}t^{K_{N-1}-1}$, the Jackson integral is
\begin{equation}\label{js:sum}
\begin{aligned}
 \mathcal I_{\mathbf K,\boldsymbol\alpha,v}^{(q,t;\mathrm J)}[f]
 &=\sum_{\substack{\lambda^{(1)},\ldots,\lambda^{(N-1)}\\\ell(\lambda^{(r)})\le K_r}}
   f(X_1,\ldots,X_{N-1})
   \prod_{r=1}^{N-1}\left[(u_rt^{-K_{r-1}})^{|\lambda^{(r)}|}
       \mathsf h_{K_r}(\lambda^{(r)};\theta_r)\right]\\
 &\quad\times\prod_{r=1}^{N-2}\mathsf R_{K_r,K_{r+1}}(\lambda^{(r)},\lambda^{(r+1)}).
\end{aligned}
\end{equation}
\begin{samepage}
\begin{prop}\label{js:main}
For every polynomial $f$ in the power sums, \eqref{js:sum} converges absolutely when
\begin{equation}\label{js:domain}
 |u_r\cdots u_s|<t^{\,s-r}
 \quad(1\le r\le s\le N-1,\ K_r>K_{r-1}).
\end{equation}
For generic parameters in this domain
\begin{equation}\label{js:functional}
 \left\langle f(\mathsf p)\right\rangle_{\mathbf K,\boldsymbol\alpha,v}^{(q,t;\mathrm J)}
 =\left\langle f(\mathbf p)\right\rangle_{\mathbf A,\mathbf M}^{(q,t)}.
\end{equation}
In particular, \eqref{eq:mbox} gives the average of a generalized Macdonald polynomial.
\end{prop}
\end{samepage}
For $N=2$ this proves the factorization conjectured in \cite{Zenkevich:2015}.
\par
On the grid \eqref{eq:chainparams} with $t=q^k$ for a positive integer $k$, the weights in \eqref{js:sum} arise as residues of the circular integrals. Appendix~\ref{app:jackson} computes these residues and extends the identity coefficient by coefficient in $u_1,\ldots,u_{N-1}$.

\backmatter

\phantomsection\pdfbookmark[1]{Acknowledgements}{sec:ack}
\section*{Acknowledgements}
The authors thank Jean-Emile Bourgine for helpful discussions. 
Generative AI tools assist the writing, literature research, coding and analytic checking. K.Z. (Hong Zhang) is supported by a classified fund from Shanghai Municipality.

\begin{appendices}
\renewcommand{\theequation}{\thesection.\arabic{equation}}

\section{Regularity of the triangular recursions}\label{app:regular}
In \eqref{eq:monic} and \eqref{eq:monicM} we need only compare the eigenvalue of the leading product with those of products reached by successive off-diagonal terms. All other coefficients vanish identically before specialization.
\par
For a single reduction at \eqref{eq:tuning}, the independent parameters of colours $c\ge3$ separate any correction changing one of their degrees, as in Section~\ref{sec:bases}. This covers all corrections after integration. Before integration it remains to consider transfers from the second colour to the first, taking $(Y,W)$ to $(\gamma,\theta)$ with $|\theta|<|W|$.
\par
For Jack polynomials $\gamma\supseteq Y$ and $\theta\subseteq W$ by Section~\ref{sec:ordinary}. At $\beta=0$ the added boxes have contents at least $a_2+L$ and the removed boxes have contents at most $a_2+L-1$ since $W_1\le L$. The energy difference therefore has a positive constant term in $\beta$. For Macdonald polynomials divide the content sums by $A_2$. Since $A_1/A_2=q^Lt^m$, all first-colour terms have $q$-degree at least $L$. The $|W|$ monomials of $\mathsf K_W$ have smaller $q$-degree and could only be matched by $\mathsf K_\theta$, which has fewer terms.
\par
For the iteration in Corollary~\ref{th:product} put $L_*=\min_r L_r\ge d_{\max}$. At step $r$ keep the original indices $r,\ldots,N$. The first colour now has parameter $a_r+\beta K_{r-1}$ or $A_rt^{K_{r-1}}$.
\par
In the Jack recursion $p^c_l\partial_{p^b_l}$ with $r\le c<b$ transfers $l$ boxes from colour $b$ to colour $c$ by Section~\ref{sec:ordinary}. At most $d_{\max}$ boxes lie outside the first colour, which receives all rectangles and never loses boxes. At $\beta=0$ the removed boxes have contents at most $a_b+d_{\max}-1$ and the added boxes have contents at least $a_c\ge a_b+L_*$ by \eqref{eq:chainparams}. Each transfer increases the constant term of the energy by at least $l(L_*-d_{\max}+1)>0$. Thus every correction has a different energy from the leading product for generic $\beta$.
\par
For Macdonald polynomials let $b>r$ be the last colour where a correction $\mathbf W$ differs from the leading tuple. Triangularity gives $|W^b|\le|Y^b|$. Cancel the identical later diagrams and divide the content sums by $A_b$. All earlier terms have $q$-degree at least $L_{b-1}$ since $A_j/A_{j+1}=q^{L_j}t^{n_j}$ and merging changes only the power of $t$. As $Y^b_1\le d_{\max}\le L_{b-1}$, equality would force $\mathsf K_{W^b}$ to contain every monomial of $\mathsf K_{Y^b}$, hence $W^b=Y^b$, a contradiction.
\par
The normalization coefficients in \eqref{eq:Jforms} are generically nonzero even without row bounds. For $c<b$ all factors of \eqref{eq:nekdef} at $x=a_c-a_b$ and $\beta=0$ are bounded below by $L_c-d_{\max}+1>0$. The weights in \eqref{nek0} at $z=A_c/A_b$ have $q$-degree at least $L_c-d_{\max}+1$. These bounds do not depend on the width of the first diagram, so they also apply after each merger and to the rectangles in \eqref{eq:vac}. At \eqref{eq:tuning} the same factors for the first two colours are bounded below by $1$ since $W_1\le L$.

\section{From circular integrals to Selberg and Jackson integrals}\label{app:domains}
Fix the numbers of integration variables $\mathbf K=(K_1,\ldots,K_{N-1})$ and a polynomial $f$ in the power sums, with $\deg p^c_k=k$. In both proofs we first identify the averages with the circular averages for \eqref{eq:chainparams}, where $K_N\ge K_{N-1}$ and $L_r>\deg f$ are integers. On this grid $\alpha_r=L_r+\beta(n_{r+1}+1)$, $v=-\beta K_N$ and $X_N=1^{K_N}$ or $\mathsf T_{K_N}$. We then vary the exponents $\alpha_1,\ldots,\alpha_{N-1},v$ in \eqref{eq:domainparams} while keeping $\mathbf K$ fixed.
\par
Restrict the rational average of Corollary~\ref{th:product} to \eqref{eq:domainparams} with $\mu_N=0$ or $M_N=1$. Appendix~\ref{app:regular} ensures that this restriction is generically well defined even for diagrams exceeding the row bounds. Write it as $P/B$. It suffices to show that the unnormalized integral with insertion $B(Bf(\mathsf p)-P)$ vanishes. The extra $B$ covers grid points where $B=0$.

\subsection{The real Selberg integral}\label{app:real}
\begin{proof}[Proof of Proposition~\ref{th:selberg}]
To deform the contour in one layer, take $1\le m\le m'$, $0<x_1\le\cdots\le x_{m'}\le1$, $0<\beta<1/m'$ and $\alpha=L+\beta(m'-m+1)$ with $L$ a positive integer. For every symmetric polynomial $F$ and every radius $R>1$ we claim that
\begin{equation}\label{eq:sector}
\begin{aligned}
 &\int_{0<z_1<\cdots<z_m<x_{m'}}
  F(Z)\omega_\beta(X,Z)
  \prod_{1\le i<j\le m}|z_i-z_j|^{2\beta}
  \prod_{i=1}^m\left[z_i^{\alpha-1}
                 \prod_{j=1}^{m'}|z_i-x_j|^{-\beta}\,dz_i\right]\\
 &\qquad=\frac{\pi^m}{m!\displaystyle\prod_{i=1}^m\sin\big(\pi\beta(m'-m+i)\big)}
                    \mathcal I_{m,L}^{(\beta)}[F](X).
\end{aligned}
\end{equation}
Take a piecewise smooth path $z=r(\phi)e^{\mathrm i\phi}$ with $r>0$, $r(0)=r(2\pi)=R$ and order the variables by $0<\phi_1<\cdots<\phi_m<2\pi$. Integrate
\[
 F(Z)\prod_{1\le I<J\le m}(z_I-z_J)^{2\beta}
 \prod_{I=1}^m\left[z_I^{\alpha-1}\prod_{j=1}^{m'}(z_I-x_j)^{-\beta}\,dz_I\right].
\]
Use arguments in $(0,2\pi)$ for $z_I$ and $z_I-x_j$. For $I<J$ choose $\arg(z_I-z_J)-(\phi_I+\phi_J)/2\in(-\pi,0)$, since the imaginary part of $e^{-\mathrm i(\phi_I+\phi_J)/2}(z_I-z_J)$ is $(|z_I|+|z_J|)\sin((\phi_I-\phi_J)/2)<0$.
\par
Linear interpolation of $r$ with the constant $R$ leaves the integral unchanged. Apply Stokes' theorem to the closed form on the swept simplex. The endpoint faces give zero since $R$ is fixed, and the collision faces give zero since $\beta>0$. Indeed, truncating at angular separation $\eta$ bounds each collision contribution by $O(\eta^{2\beta})$, and the faces at the joins cancel in pairs.
\par
For small $\delta>0$ let $r$ decrease linearly from $R$ to $\delta$ on $[0,\delta]$, stay at $\delta$ until $2\pi-\delta$, then increase linearly to $R$. As $\delta\downarrow0$ the inner arc contributes $O(\delta^\alpha)$ per variable on it. On the two remaining pieces use $r$ as parameter. The derivatives $dz/dr$ are uniformly bounded and $|re^{\mathrm i\phi}-x_j|\ge|r-x_j|$, so $m'\beta<1$ gives an integrable majorant even when the $x_j$ coincide.
\par
Sort the limiting points as $0<z_1<\cdots<z_m<R$ and sum over the two sides of the interval for each point. Put $\theta=\pi\beta$. On the upper side $z_i$ precedes the $i-1$ smaller points and the orientation is reversed. On the lower side it follows them, giving a phase $e^{2\mathrm i\theta}$ for each pair. The $m'-b_i$ negative differences $z_i-x_j$ have argument $\pi$ on both sides. The positive differences and $z_i$ itself have argument $0$ above and $2\pi$ below. Since $\alpha=L+\beta(m'-m+1)$ with $L$ integral, the two contributions give
\[
 e^{-\mathrm i(m'-b_i)\theta}\big(e^{2\mathrm i(m'-m+i-b_i)\theta}-1\big)
 =2\mathrm i e^{-\mathrm i(m-i)\theta}\sin\big((m'-m+i-b_i)\theta\big).
\]
If $b_i\ge m'-m+i$ for some $i$, equality holds at the last such index since $b_i$ is nondecreasing and $b_m\le m'$. Hence the contributions vanish precisely in the chambers excluded by \eqref{eq:sine}, including $z_m>x_{m'}$. The limit is the left side of \eqref{eq:sector} times
\[
 (2\mathrm i)^m e^{-\mathrm i\theta\binom m2}\prod_{i=1}^m\sin\big((m'-m+i)\theta\big).
\]
On the circle $r=R$ we have
\[
 (z_I-z_J)^{2\beta}=e^{-\mathrm i\theta}z_I^\beta z_J^\beta|1-z_I/z_J|^{2\beta},\qquad
 (z_I-x_j)^{-\beta}=z_I^{-\beta}(1-x_j/z_I)^{-\beta}.
\]
The power of $z_I$ accompanying $dz_I/z_I$ is $\alpha-m'\beta+(m-1)\beta=L$. The remaining integrand is symmetric, so the ordered circle contributes $e^{-\mathrm i\theta\binom m2}(2\pi\mathrm i)^m\mathcal I_{m,L}^{(\beta)}[F](X)/m!$. Comparing the two integrals proves \eqref{eq:sector}.
\par
Fix an integer $K_N\ge K_{N-1}$ and put $v=-\beta K_N$ and $\alpha_r=L_r+\beta(n_{r+1}+1)$. Take $P,B$ polynomial in $\boldsymbol\alpha,K_N,\beta$. All integrals converge absolutely for $0<\beta<\beta_0(K_N)$ with $\beta_0(K_N)$ independent of the integers $L_r>\deg f$. Indeed, increasing any $L_r$ can only decrease the density on the unit cube. If there are $p$ factors with negative exponents, each is integrable to the power $p$ for small enough $\beta$, so H\"older's inequality applies. We also take $\beta_0(K_N)K_r\le1$ for every $r$, as required in \eqref{eq:sector}. At $X_N=1^{K_N}$ the last chamber weight is one and the factors coupling the last two layers give the exponent $v$ at $1$.
\par
Apply \eqref{eq:sector} from $r=1$ to $N-1$, skipping empty layers. The insertion is symmetric in each layer and \eqref{eq:ordinary} leaves a polynomial symmetric in the next one. The constants cancel on division by the integral of $1$. This integral is positive since the weights are positive on admissible chambers, which include the region where successive layers are strictly separated.
\par
For each fixed $\mathbf L$, Corollary~\ref{th:product} thus gives the vanishing of the integral with insertion $B(Bf(\mathsf p)-P)$ for generic $\beta$ in this interval. The same H\"older estimate gives continuity on compact subintervals, so the integral vanishes throughout the interval.
\par
At fixed $K_N$ and $\beta$ in this range, vary the $\alpha_r$ one at a time by setting $L_r=\deg f+1+s$. Let $g(s)$ denote the integral with the same insertion. Relative to $s=0$, the measure acquires the factor $(\prod_{i=1}^{K_r}x_{r,i})^s$, of modulus at most one for $\Re s\ge0$. Since the insertion is polynomial in $s$, absolute convergence at $s=0$ gives holomorphy for $\Re s>0$ and at most polynomial growth on $\Re s\ge0$.
\par
The integer evaluations give $g(k)=0$ for every positive integer $k$. Carlson's theorem \cite{Forrester:2008} applied to $s\mapsto g(s+1)$ gives $g(s)=0$ for $\Re s\ge1$, hence for $\Re s>0$ by holomorphy. Repeating this argument for each $r$ proves the vanishing for $\Re\alpha_r>\deg f+1+\beta(n_{r+1}+1)$ for all $r$.
\par
To vary $v=-\beta K_N$, fix the $\alpha_r$ with $\Re\alpha_r>\deg f+1$ for all $r$. For each integer $K_N\ge K_{N-1}$ the preceding inequalities then hold for all sufficiently small $\beta>0$, depending on $K_N$. For $K_N$ in any bounded set the integral with insertion $B(Bf(\mathsf p)-P)$ is holomorphic near $\beta=0$. The sine ratios have removable singularities there, and the same H\"older estimate applies for small absolute values of the exponents of the differences and the endpoint factors. Outside the polynomial insertion only $\prod_i(1-x_{N-1,i})^{-\beta K_N}$ depends on $K_N$. Thus every Taylor coefficient in $\beta$ is polynomial in $K_N$. By the preceding step it vanishes at every integer $K_N\ge K_{N-1}$, so it vanishes identically. For $\beta\ne0$ we can use $v$ in place of $K_N$, giving the identity on an open set of $(\boldsymbol\alpha,v,\beta)$.
\par
Factor out the chamber weights and clear the sine denominators. By H\"older's inequality the real parts giving absolute convergence in all admissible chambers form a convex set. In the interior the sum of the densities at the vertices of a small box gives local domination, hence holomorphy. At a convergent boundary point we approach along a segment from the interior, using the two endpoint densities for domination. Continuation and division by the cleared factors and the integral of $1$ give \eqref{eq:selberg_eq}.
\end{proof}

\subsection{The Jackson lattice}\label{app:jackson}
\begin{proof}[Proof of Proposition~\ref{js:main}]
Take $t=q^k$ with $k$ a positive integer. In \eqref{eq:medge} set $X=\mathsf T_{m'}(\nu)$ with $m\le m'$ and write
\[
 \Delta(Z)=\prod_{i\ne j}(z_i/z_j;q)_k,\qquad D_\nu(x)=\prod_{j=1}^{m'}(x_j/x;q)_k.
\]
The density is $\Delta(Z)\prod_i z_i^L/D_\nu(z_i)$ relative to $\prod_i dz_i/(2\pi\mathrm i z_i)$. There is no pole at the origin since $L+k(m'-m+1)>0$. The poles $x_jq^s$, $0\le s<k$, are simple. The factor $\Delta$ kills choices whose exponents of $q$ differ by less than $k$. Thus, in increasing order, the surviving points are $\mathsf T_m(\lambda)$. They come from distinct indices $j_1<\cdots<j_m$, so $j_i\le m'-m+i$ and $\lambda_i\ge\nu_{m'-m+i}$.
\par
Compare the residues with those for $\lambda=\nu=\varnothing$. Put $y_i=t^{m-i}$, $e_{ij}=\lambda_i-\nu_j$ and $\gamma_{ij}=j-i+m-m'$. Reversing the $k$ factors in each shifted factorial gives
\[
 \frac{D_\varnothing(y_i w)}{D_\nu(q^{\lambda_i}y_i w)}
 =t^{m'\lambda_i-|\nu|}\prod_{j=1}^{m'}
 \frac{(wqt^{\gamma_{ij}-1};q)_{e_{ij}}}{(wqt^{\gamma_{ij}};q)_{e_{ij}}}.
\]
As $w\to1$ the left side gives the ratio of the residues at $q^{\lambda_i}y_i$ and $y_i$, with value zero if the first pole is absent. Cancelling before evaluation on the right gives row $i$ of $\mathsf R_{m,m'}$ times the displayed power of $t$. Pairing $i,j$ with $j,i$ and using \cite{Warnaar:2009} gives
\[
 \frac{\Delta(\mathsf T_m(\lambda))}{\Delta(\mathsf T_m)}
 =t^{-(m-1)|\lambda|}\mathsf h_m(\lambda;qt^{m-1}).
\]
Including $\prod_i z_i^L$ gives the weight
\[
 (q^Lt^{m'-m+1})^{|\lambda|}t^{-m|\nu|}
 \mathsf h_m(\lambda;qt^{m-1})\mathsf R_{m,m'}(\lambda,\nu)
\]
up to a nonzero factor independent of both diagrams, including the $m!$ permutations.
\par
Take the residues from the last layer to the first on \eqref{eq:chainparams}, where $u_r=q^{L_r}t^{n_{r+1}+1}$. At each step the preceding integrals give a symmetric polynomial by \eqref{eq:ordinary}. For $m=K_{N-1}$ the last layer gives $(qt^{m-1};q,t)_\lambda\mathsf R_{m,K_N}(\lambda,\varnothing)=(d;q,t)_\lambda$ with $d=\theta_{N-1}=qt^{m-K_N-1}$. We obtain \eqref{js:sum} up to a common factor. It is finite since $\lambda_1\le\nu_1+k(m'-m+1)-1$ at each nonempty layer.
\par
Take $P,B$ polynomial in $\mathbf u=(u_1,\ldots,u_{N-1})$, $d$ and $t$ at fixed $q$. For fixed $\mathbf L,K_N$ the circular integral with insertion $B(Bf(\mathsf p)-P)$ vanishes also at $t=q^k$ by continuity from generic $t$. By the residue calculation the corresponding Jackson sum is polynomial in $\mathbf u$ and vanishes at all $u_r=q^{L_r}t^{n_{r+1}+1}$, hence identically. In the full series each coefficient involves finitely many tuples and is polynomial in $d$ and rational in $t$, since $\sigma_N^j p_j(X_N)=(1-\mathfrak b^{-j})/(1-t^{-j})$ and $\mathfrak b^{-1}=d/(qt^{K_{N-1}-1})$. Each coefficient vanishes first at infinitely many $d$ for fixed $k$, then identically in $t$ as $k$ varies. We can sum this formal identity wherever both series converge absolutely.
\par
Finally $\mathsf h_m(\lambda;d)=O(t^{2n(\lambda)})$ since the numerator products are bounded and the hook products are bounded below row by row by $(t;q)_\infty$ and $(q;q)_\infty$. For $e_{ij}=-l<0$ we have $\gamma_{ij}<0$ on the support, and the corresponding factor of $\mathsf R$ is $t^l(t^{-\gamma_{ij}};q)_l/(t^{1-\gamma_{ij}};q)_l\le t^l$. For $e_{ij}\ge0$ each denominator except the last cancels against the next numerator. The remaining numerator factors have bounded product and the last denominator is at least $(qt^{m-i};q)_\infty$. Hence
\[
 t^{-m|\nu|}|\mathsf R_{m,m'}(\lambda,\nu)|\le C t^{-\sum_{i,j}\min(\lambda_i,\nu_j)},\qquad
 \sum_{i,j}\min(\lambda_i,\nu_j)\le n(\lambda)+n(\nu)+|\lambda\cap\nu|,
\]
where the second bound follows by separating $i>j$, $i<j$ and $i=j$. The $n$ terms are absorbed by the one-layer weights. Each position $(i,j)$ present in consecutive diagrams over a maximal interval $[r,s]$ thus contributes $|u_r\cdots u_s|t^{r-s}$ to the bound. Such an interval starts only where $K_r>K_{r-1}$ by the support condition. By \eqref{js:domain} these factors are bounded by $\delta^{s-r+1}$ for some $\delta<1$. This gives a summable geometric bound in the total size since the row counts are bounded. The lattice coordinates are bounded, so we may divide the summed identity at generic parameters to obtain \eqref{js:functional}.
\end{proof}

\end{appendices}

\phantomsection\pdfbookmark[1]{References}{sec:refs}
\bibliography{ycwz}

\end{document}